\documentclass[11pt, letterpaper]{article}
\usepackage[margin=1in]{geometry}

\usepackage[utf8]{inputenc}
\usepackage[english]{babel}
\usepackage[T1]{fontenc}
\usepackage{amsmath}
\usepackage{amsthm}
\usepackage{amsfonts}
\usepackage{booktabs,tabularx}
\usepackage{graphicx,subfig}
\usepackage{float}
\usepackage{pgfplots}
\pgfplotsset{compat=1.14, set layers}
\usepackage{bm}
\usepackage{dsfont}

\usepackage{mathtools}
\usepackage{footmisc}
\usepackage{amssymb}
\usepackage{subfig}
\usepackage{enumitem}
\usepackage{setspace}
\usepackage{caption} 
\usepackage{float}
\usepackage{thm-restate}
\usepackage{xspace,xcolor}
\usepackage{framed}
\usepackage{soul}
\usepackage{algorithm}
\usepackage{todonotes}
\usepackage{tcolorbox}
\tcbuselibrary{breakable}
\usepackage{authblk}

\usepackage{mdframed}
\usepackage[algo2e,noend,ruled,linesnumbered]{algorithm2e}
\DontPrintSemicolon 

\usepackage{thmtools}
\makeatletter
\@ifundefined{newcounteralias}{}{%
  \renewcommand\thmt@autorefsetup{%
    \@xa\def\csname\thmt@envname autorefname\@xa\endcsname
    \@xa{\thmt@thmname}%
  }%
}
\makeatother

\definecolor{algblue}{HTML}{6082B6}
\newtcolorbox[auto counter]{algobox}[2]{
    breakable,
    colback=black!5!white,
    colframe=algblue,
    coltitle=white,
    fonttitle=\bfseries,
    boxrule=0.5pt,
    title={Algorithm~\thetcbcounter: #1},
    title after break={Algorithm~\thetcbcounter: #1 (continued)},
    label type=algorithm,
    label={#2},
}

\definecolor{refcolor}{rgb}{0.23, 0.27, 0.29}
\usepackage[hypertexnames=false]{hyperref}
\hypersetup{
	unicode=false,          
	colorlinks=true,        
	linkcolor=blue,         
	citecolor=purple,       
	filecolor=magenta,      
	urlcolor=blue           
}
\usepackage[capitalize, nameinlink]{cleveref}

\newtheorem{theorem}{Theorem}[section]
\newtheorem*{theorem*}{Theorem}
\newtheorem{lemma}[theorem]{Lemma}

\newtheorem{corollary}[theorem]{Corollary}
\newtheorem{definition}[theorem]{Definition}

\newtheorem{observation}[theorem]{Observation}

\newtheorem*{fact*}{Fact}
\newtheorem*{result*}{Result}

\newtheorem*{lemma*}{Lemma}
\newtheorem*{definition*}{Definition}

\Crefname{paragraph}{Paragraph}{Paragraphs}
\Crefname{observation}{Observation}{Observations}
\Crefname{restatement}{Restatement}{Restatements}
\Crefname{fact}{Fact}{Facts}
\Crefname{algline}{Line}{Lines}

\newcommand{\local}{\textsf{LOCAL}\xspace}

\newcommand{\poly}{\operatorname{\text{{\rm poly}}}}

\usepackage{bbm}
\crefformat{equation}{(#2#1#3)}
\crefrangeformat{equation}{(#3#1#4)--(#5#2#6)}
\crefmultiformat{equation}{(#2#1#3)}{ and~(#2#1#3)}{, (#2#1#3)}{ and~(#2#1#3)}

\newif\ifdraft
\drafttrue

\title{Deterministic Distributed Maximal Matching in Nearly-Logarithmic Time \medskip}
\author[$\dagger$]{Sebastian Brandt}
\author[$\dagger$]{Rustam Latypov}
\author[$\dagger$]{Philipp Schneider}
\date{}

\affil[$\dagger$]{CISPA Helmholtz Center for Information Security}

\begin{document}
	
\maketitle

\begin{abstract}
	We present the first deterministic \local algorithm for distributed maximal matching with a nearly-logarithmic runtime of $O(\log n \cdot \log^2 \log n)$ rounds.
	In light of the known lower bound of $\Omega(\log n / \log \log n)$ rounds by Balliu, Brandt, Hirvonen, Olivetti, Rabie, and Suomela [FOCS'19], our algorithm is optimal up to a $\poly(\log \log n)$ factor, thereby settling the deterministic complexity of maximal matching to  $\widetilde\Theta(\log n)$, where $n$ denotes the number of vertices in the graph.
	
	Combining our result with the shattering framework of Barenboim, Elkin, Pettie, and Schneider [FOCS'12] (with the analysis of Davies-Peck, Ghaffari, Halldórsson, Maus, and Nolin [arXiv'26]) also improves the state-of-the-art randomized complexity for maximal matching to $O(\log \Delta) + O(\log \log n \cdot \log^2 \log \log n)$, where $\Delta$ denotes the maximum degree of the graph.
\end{abstract}
\medskip

\tableofcontents
\thispagestyle{empty}

\clearpage
\pagenumbering{arabic}

\section{Introduction}\label{sec:introduction}
In this work, we study the deterministic complexity of maximal matching in the \local model of distributed computation.
Maximal matching is one of the classic symmetry-breaking problems studied throughout the history of distributed computing.

Since the introduction of the \local model~\cite{linial-1992-locality-in-distributed-graph-algorithms}, one of the major objectives of research in this area has been to obtain optimal algorithms for fundamental problems.
A group of problems firmly in the center of attention for almost four decades consists of the four central symmetry-breaking problems: maximal independent set (MIS), maximal matching, $(\Delta + 1)$-vertex coloring, and $(2\Delta - 1)$-edge coloring, where $\Delta$ denotes the maximum degree of the input graph.
All four of these problems have seen a tremendous evolution in terms of improved complexity upper and lower bounds over the years.
A particularly noteworthy breakthrough result was the design of a deterministic polylogarithmic-time algorithm for a problem called \emph{network decomposition} by Rozho\v n and Ghaffari~\cite{rozhon-ghaffari-2020-polylogarithmic-time-deterministic}; this result directly implies that all four symmetry-breaking problems can be solved deterministically in $O(\poly(\log n))$ rounds, where $n$ denotes the number of vertices of the input graph.
This bound had been known before for maximal matching~\cite{hanckowiak-karonski-panconesi-1998-on-the-distributed} and $(2\Delta - 1)$-edge coloring~\cite{fischer-ghaffari-kuhn-2017-deterministic-distributed}, but not for the other two problems.
On the lower bound side, an $\Omega(\sqrt{\log n/\log \log n})$-round lower bound for MIS and maximal matching had been known for a long time due to a seminal work by Kuhn, Moscibroda, and Wattenhofer~\cite{kuhn-moscibroda-wattenhofer-2016-local-computation}.
Roughly at the same time as the work by Rozho\v n and Ghaffari, the lower bounds for MIS and maximal matching were improved to $\Omega(\log n/\log \log n)$ rounds~\cite{balliu-brandt-etal-2021-lower-bounds-for-maximal}.
At that point in time (i.e., in 2020), no better lower bounds for $(\Delta + 1)$-vertex coloring and $(2\Delta - 1)$-edge coloring than the long-standing $\Omega(\log^* n)$-round lower bound by Linial~\cite{linial-1992-locality-in-distributed-graph-algorithms} were known.

Since then, the upper bounds for our four symmetry-breaking problems have been gradually improved over a sequence of papers~\cite{ghaffari-grunau-rozhon-2021-improved-deterministic,ghaffari-kuhn-2021-deterministic-distributed-vertex,faour-ghaffari-etal-2023-local-distributed-rounding,ghaffari-grunau-etal-2023-improved-distributed-network,ghaffari-grunau-2023-faster-deterministic-distributed,ghaffari-grunau-2024-near-optimal-deterministic-network,ghaffari-grunau-2026-faster-deterministic-distributed-matching}, resulting in the current state of the art of $\widetilde{O}(\log^{8/5} n)$ rounds\footnote{We use $\widetilde{O}(\cdot)$ to hide a factor that is polylogarithmic in the argument.} for maximal matching~\cite{ghaffari-grunau-2026-faster-deterministic-distributed-matching} and $\widetilde{O}(\log^{5/3} n)$ rounds for the other three problems~\cite{ghaffari-grunau-2024-near-optimal-deterministic-network}.
In contrast, on the lower bound side, only a single and very recent improvement has been found: $(\Delta + 1)$-vertex coloring requires $\Omega(\sqrt{\log n/\log \log n})$ rounds~\cite{balliu-brandt-etal-2026-lower-bound}.
As such, for all four central symmetry-breaking problems, there are still polynomial gaps between the lower and upper bounds (and in the case of $(2\Delta - 1)$-edge coloring even a considerably superpolynomial gap).

\subsection{Our Contributions}\label{sec:our-contributions}
We present the first nearly optimal deterministic algorithm for one of the four central symmetry-breaking problems.

\begin{restatable}{theorem}{detresult}\label{thm:det-result}
	There is a deterministic $O(\log n \cdot \log^2 \log n)$-round \local algorithm for computing a maximal matching on $n$-vertex graphs.
\end{restatable}

\Cref{thm:det-result} improves on the previous state of the art of $\widetilde{O}(\log^{8/5} n)$ rounds~\cite{ghaffari-grunau-2026-faster-deterministic-distributed-matching}.
In light of the state-of-the-art lower bound of $\Omega(\log n/\log \log n)$ rounds for deterministic maximal matching~\cite{balliu-brandt-etal-2021-lower-bounds-for-maximal}, the runtime our algorithm achieves is optimal up to a $\poly(\log \log n)$-factor.
Our runtime also matches the state-of-the-art \emph{randomized} runtime of $O(\log n)$ rounds~\cite{israeli-itai-1986-a-fast-and-simple-randomized-parallel} up to a $\poly(\log \log n)$-factor.
Moreover, by plugging the algorithm from \Cref{thm:det-result} into the framework of \cite{barenboim-elkin-etal-2016-the-locality-of-distributed,daviespeck2026robustshatteringarguments}, we obtain the following corollary.

\begin{corollary}\label{cor:rand-result}
	There is a randomized \local algorithm that computes a maximal matching on $n$-vertex graphs of maximum degree $\Delta$ in $O(\log \Delta + \log \log n \cdot \log^2 \log \log n)$ rounds w.h.p. (i.e., with probability at least $1 - 1/n$).
\end{corollary}

\Cref{cor:rand-result} improves on the previous state of the art of $O(\log \Delta) + \widetilde{O}(\log^{8/5} \log n)$ rounds~\cite{ghaffari-grunau-2026-faster-deterministic-distributed-matching}.
Moreover, due to~\cite{balliu-brandt-etal-2021-lower-bounds-for-maximal}, it is known that no randomized algorithm for maximal matching can have a runtime of $o(\Delta) + o(\log \log n/\log \log \log n)$ rounds.
Hence, the dependency on $n$ in \Cref{cor:rand-result} is optimal up to a $\poly(\log \log \log n)$-factor, unless one increases the dependency on $\Delta$ from logarithmic all the way to linear.

We would like to point out that the algorithm we develop to obtain \Cref{thm:det-result} is conceptually quite simple.
Notably, it does not require major tools like network decomposition or a general-purpose local rounding scheme, which were used in the previous improvements for the four symmetry-breaking problems since~\cite{rozhon-ghaffari-2020-polylogarithmic-time-deterministic}.
Instead, our algorithm relies on simple ideas for maximal matching such as proposals.
In the following, we give a bird's-eye view of our approach.

\paragraph{Our approach.}
To keep things simple, we will discuss our approach here only on a high level, ignoring certain technical details (which may make some of our claims formally incorrect while hopefully still providing the correct intuition).
A considerably more detailed overview is presented in \Cref{sec:technical-ow}.

Our overall algorithm consists of an initial $O(\log n)$-round preprocessing step and $O(\log n)$ phases, each of which is performed in $O(\log^2 \log n)$ rounds.
In each phase, we compute a matching and then remove the edges selected into the matching together with their neighboring edges from the considered graph.
The matching our algorithm returns is simply the union of the matchings computed in the $O(\log n)$ phases.
The manner in which we compute those matchings ensures that after each phase the number of edges has dropped by a constant factor, thereby guaranteeing that $O(\log n)$ phases suffice to obtain a maximal matching.

Each phase consists of a constant-time preprocessing step and $O(\log \log n)$ subphases, each of which is performed in $O(\log \log n)$ rounds.
In the preprocessing step, the goal is to select a ``sufficiently large'' subset of edges such that each vertex is incident to only $O(\log n)$ selected edges.
This is achieved by letting each vertex propose to up to $O(\log n)$ neighbors and then accept up to $O(\log n)$ proposals.
The edges over which accepted proposals were sent then constitute the desired selection of edges.

The desired guarantee that the set of selected edges is ``sufficiently large'' follows from the way in which the vertices choose which proposals to make: in the initial $O(\log n)$-round preprocessing step at the very beginning of the entire algorithm, each vertex computes a single preference list that governs which neighbors to propose to in the constant-time preprocessing steps of all phases.
The computation of these preference lists lies at the heart of our algorithm: guaranteeing that these lists have certain combinatorial properties (and showing that they can still be computed in $O(\log n)$ rounds) is key to proving that the edge selection computed above is sufficiently large.
In turn, the fact that the edge selection is sufficiently large is essential for showing that sufficiently many edges are removed at the end of each phase.

To summarize, up to this point, we have achieved that the constant-time preprocessing step at the beginning of a phase results in a sufficiently large selection of edges such that the number of selected edges a vertex is allowed to be incident to is bounded by $O(\log n)$.
In the $O(\log \log n)$ subphases, the goal is to turn this edge selection into a matching by unselecting not ``too many'' edges.
More precisely, in each subphase, the goal is to unselect a small number of edges such that the limit bounding how many incident edges of a vertex are allowed to be selected is halved.
As this limit stands at $O(\log n)$ after the initial preprocessing step of the respective phase, $O(\log \log n)$ subphases (in each of which the limit is halved) suffice to bring the limit down to a constant, after which a postprocessing step can then select a large matching among the remaining selected edges.

What remains is to explain how a subphase halves the limit without unselecting too many edges.
To this end, we glue selected edges together into walks of length $2$, then walks of length $2$ into walks of length $4$, and so on until, intuitively\footnote{While we believe that this explanation provides the right intuition, we would like to point out that it is technically incorrect on some graphs. In particular, for technical reasons, there are graphs where no selected edge ends up in a long walk, but those graphs still behave well in our analysis. Also, we do not necessarily always glue walks of the same length together and therefore may end up with walks of a length that is not a power of $2$.}, many of the selected edges are part of walks of length $\Theta(\log \log n)$ (which are still short enough so that the entire computation can be performed in the $O(\log \log n)$ rounds we allot for each subphase).
We then unselect every second edge of each of the obtained walks, thereby guaranteeing that the number of selected edges incident to a vertex sufficiently drops while not unselecting too many edges.

While there are a number of technical details that require minor adaptations of this overall simple outline, one of these details is crucial to make the overall algorithm and analysis work: instead of bounding the number of edges in some steps of the above outline, we actually bound a slightly more involved notion we call \emph{potential}.
Roughly speaking, the potential induced by a selection of edges does not only count the edges, but computes a weighted count where the edges are weighted by the degrees of the endpoints.
This caters to the fact that the true goal of a phase is not to ensure that sufficiently many \emph{selected} edges remain at the end of the phase, but to ensure that the set of edges that are \emph{selected or incident to a selected edge} is sufficiently large, as this set constitutes precisely those edges that we remove at the end of the phase.

\subsection{Further Related Work}\label{sec:related-w}
In this section, we provide an overview of the upper and lower bounds for deterministic maximal matching obtained over the years.
For simplicity, we restrict attention to results obtaining complexities purely as a function of the number $n$ of vertices and collect these results in \Cref{tab:det-mm}.

\begin{table}[H]
	\centering
	\footnotesize
	\setlength{\tabcolsep}{3pt}
	\renewcommand{\arraystretch}{1.02}
	\captionsetup{font=small}
	\caption{Deterministic maximal matching in the \local model.}
	\label{tab:det-mm}
	\begin{tabularx}{\linewidth}{@{}l!{\hspace{4pt}}>{\raggedright\arraybackslash}Xl!{\hspace{4pt}}l@{}}
		\toprule
		\textbf{Rounds} & \textbf{Authors and reference} & \textbf{Venue} & \textbf{Year} \\
		\midrule
		\multicolumn{4}{@{}c}{\textit{Upper bounds}} \\[4pt]
		$2^{O(\sqrt{\log n\log\log n})}$
		& Awerbuch, Goldberg, Luby, Plotkin~\cite{awerbuch-goldberg-etal-1989-network-decomposition-and}
		& FOCS & 1989 \\
		$2^{O(\sqrt{\log n})}$
		& Panconesi, Srinivasan~\cite{panconesi-srinivasan-1992-improved-distributed}
		& STOC & 1992 \\
		$O(\log^7 n)$
		& Hańćkowiak, Karoński, Panconesi~\cite{hanckowiak-karonski-panconesi-1998-on-the-distributed}
		& SODA & 1998 \\
		$O(\log^4 n)$
		& Hańćkowiak, Karoński, Panconesi~\cite{hanckowiak-karonski-panconesi-1999-a-faster-distributed}
		& PODC & 1999 \\
		$O(\log^3 n)$
		& Fischer~\cite{fischer-2017-improved-deterministic-distributed}
		& DISC & 2017 \\
		$\widetilde O(\log^2 n)$
		& Ghaffari, Grunau~\cite{ghaffari-grunau-2023-faster-deterministic-distributed}
		& STOC & 2023 \\
		$\widetilde O(\log^{5/3} n)$
		& Ghaffari, Grunau~\cite{ghaffari-grunau-2024-near-optimal-deterministic-network}
		& FOCS & 2024 \\
		$\widetilde O(\log^{8/5} n)$
		& Ghaffari, Grunau~\cite{ghaffari-grunau-2026-faster-deterministic-distributed-matching}
		& arXiv & 2026 \\
		\addlinespace[2pt]
		$\boldsymbol{\widetilde O(\log n)}$
		& \textbf{This work} (\Cref{thm:det-result})
		& & \\
		\midrule
		\multicolumn{4}{@{}c}{\textit{Lower bounds}} \\[4pt]
		$\Omega(\log^* n)$
		& Linial~\cite{linial-1987-distributive-graph-algorithms-global}
		& FOCS & 1987 \\
		$\Omega\!\left(\sqrt{\log n / \log\log n}\right)$
		& Kuhn, Moscibroda, Wattenhofer~\cite{kuhn-moscibroda-wattenhofer-2004-what-cannot-be}
		& PODC & 2004 \\[2pt]
		$\Omega\!\left(\log n /\log\log n\right)$
		& Balliu, Brandt, Hirvonen, Olivetti, Rabie, Suomela~\cite{balliu-brandt-etal-2019-lower-bounds-for-maximal}
		& FOCS & 2019 \\
		\bottomrule
	\end{tabularx}
\end{table}

\section{Preliminaries and Roadmap}\label{sec:preliminaries}

Throughout this work, we will use $G=(V,E)$ to denote our input graph, $n$ for the number of vertices and $m$ for the number of edges.
We will denote the degree of vertex $v \in V$ by $d_v$, and, for an edge set $E'\subseteq E$, use $N[E']$ to denote the set of edges in $E'$ along with all its adjacent edges.
Next, we describe our model of computation and problem statement more formally.

\paragraph{The \local model.}
In the \local model of distributed computation, each vertex of the input graph is considered as a computational device and each edge is a communication link over which these devices can communicate.
Computation is divided into synchronous rounds: in each round, each vertex first sends a message of unlimited size to each of its neighbors and then, upon receiving the messages sent to it by its neighbors, may perform some arbitrarily complex internal computation.
Nodes have unique \emph{identifiers} (or IDs) from a range $[N]$, where $N = N(n) \geq \max\{2,n\}$ is polynomial in $n$. Initially, each vertex is only aware of its own degree, its own identifier and the common upper bound $N$.
Each vertex executes the same algorithm and has to terminate at some point, upon which it provides some local output; the entirety of the local outputs across all vertices constitutes the global output of the algorithm. The runtime of such a distributed algorithm on the input graph is simply the number of rounds until the last vertex terminates.

\paragraph{Maximal matching.}
In this work, we consider the worst-case complexity of the maximal matching problem. In the maximal matching problem, the task is to compute an inclusion-maximal matching, i.e., a set $M$ of edges such that any two edges in $M$ are non-neighboring and no edge from $E(G) \setminus M$ can be added to $M$ without destroying this property.
In the \local model, formally each vertex is required to output for each incident edge whether it is in the matching or not such that, for each edge, the two endpoints agree on the decision for this edge (and the induced global solution is indeed a maximal matching).

\paragraph{Roadmap.}
In \Cref{sec:technical-ow}, we give a high-level technical overview of the algorithm, its underlying proof strategy, and the so-called \emph{preference lists}. In \Cref{sec:algorithm}, we give the whole algorithm, which is broken into five subsections describing the individual steps. In \Cref{sec:init}, we compute an initial set of proposals that we later refine into a matching in \Cref{sec:shortening,sec:commit,sec:fix}. In \Cref{sec:final-proof} we put everything together and prove \Cref{thm:det-result}. \Cref{sec:preflist} describes the method of obtaining preference lists, which are essential in obtaining the initial set of proposals of \Cref{sec:init}. While quite technical, it is standalone, used once as preprocessing, and not prerequisite reading for the other sections.

\section{Technical Overview}\label{sec:technical-ow}

Our approach is based on repeatedly finding a matching, removing it along with all adjacent edges, and recursing on the graph induced by the remaining edges. In each step, the number of edges in the graph will decrease by a constant factor. Repeating this $O(\log n)$ times suffices to find a maximal matching for the input graph. We achieve this constant-factor decrease in $O(\log^2 \log n)$ rounds.

\subsection{Iterative Matching Removal with a Proposal Algorithm}

In order to find the aforementioned matchings, nodes will send ``proposals'' to neighbors, intuitively proposing to add the connecting edge to the matching computed in the respective step.
For simplicity, we will often identify a proposal with the edge over which it is sent.\footnote{Note that several proposals might be sent over the same edge, in which case we can imagine each of those proposals to be identified with a separate copy of the edge, if needed.}
To figure out which neighbors to propose to, at the very start of the algorithm each vertex $v$ computes a \emph{preference list} $L_v$ of its neighbors. This list is computed in a specific way, only once at the start of the algorithm. In particular, it will remain unchanged between repeatedly finding matchings and removing edges from the graph. 

Let $G=(V,E)$ be a simple graph with $m$ edges. For an edge set $E'\subseteq E$, let $N[E']$ denote the set consisting of all edges that are contained in $E'$ or adjacent to some edge in $E'$. We begin by orienting every edge from its lower-degree endpoint to its higher-degree endpoint, breaking ties by orienting from lower to higher ID. Nodes are allowed to propose only to outgoing neighbors. Next, every vertex of positive out-degree proposes to some of its neighbors according to its preference list. This results in an initial set of proposals $F \subseteq E$.
The concrete details of the algorithm up to this point will ensure that, for some parameter $P$, each vertex has at most $P$ outgoing and at most $P$ incoming proposals, proposals are sufficiently spread out across the graph, and sufficiently many high-degree nodes are proposed to. Due to the specific construction of our preference lists, we will be able to show that
\begin{equation} \label{eq:sum}
	2 |N[F]| \geq \frac{m}{32}~.
\end{equation}

In other words, we show that if we accept every proposal in $F$ to the matching and remove $N[F]$ from the graph, we remove a constant fraction of the edges. However, we cannot do this directly as the proposals in $F$ can be adjacent. Working with \eqref{eq:sum} directly is impractical, so we introduce a more flexible notion, which we call the \emph{potential} of $F$, defined as
\begin{equation*}
	Q \coloneqq \sum_{v \in V} d_v \frac{x_v}{P}~,
\end{equation*}
where $d_v$ denotes the degree of vertex $v$, $x_v$ denotes the total number of proposals received by $v$, and $P$ denotes the limit of outgoing and incoming proposals for every vertex. As we decrease the proposal limit throughout the algorithm, we always use the current limit in the denominator of $Q$.
Intuitively, the potential $Q$ measures how much of the
total degree of the graph is reached by our proposals,
where each node contributes its degree proportionally to
how many proposals it received (at most $P$).

The key property of potential $Q$ that we will show to hold is that it is sandwiched between the quantities in \eqref{eq:sum}, i.e.,
\begin{equation} \label{eq:inbetween}
	2|N[F]| \geq Q \geq \frac{m}{32}~.
\end{equation}

The first inequality is straightforward: Since every vertex receives at most $P$ proposals, it holds that $x_v/P \leq 1$. Additionally, every edge incident to a vertex receiving a proposal belongs to \(N[F]\) and is counted at most twice. The second inequality, however, is highly nontrivial and is due to the particular choices of our preference lists. The fact that potential $Q$ sits between the two quantities in \eqref{eq:sum} makes it extremely useful for analysis: We will eventually refine $F$ into a matching, such that its potential $Q$ retains a sufficiently large lower bound, which also applies to $\big|N[F]\big|$, the number of edges we will remove from the graph. 

More specifically, the goal is to refine $F$ into a matching by removing proposals from it, while ensuring that $Q$ remains bounded from below by some constant fraction of $m$.
We describe in the following the high-level structure of this refinement.
The initial maximum number of outgoing and incoming proposals for every vertex is $P$, which we choose to be of order $\log n$. We devise a process for halving this bound on the number of outgoing and incoming proposals per vertex in $O(\log \log n)$ rounds. Repeating this halving process $O(\log \log n)$ times brings the maximum number of outgoing and incoming proposals per vertex to a constant, using $O(\log^2 \log n)$ rounds in total.

Our approach for one halving iteration is as follows. Each vertex pairs its outgoing proposals into length-2 walks, and we mark the higher-degree endpoint of each walk. Then, for $\log \log \log n$ \emph{connecting steps}, we glue walks together at their marked endpoints, and then re-mark the new resulting walks. This creates walks of length $O(\log \log n)$. A halving iteration ends by communicating across these long walks, keeping alternating proposals and disregarding the rest. Since we keep alternating proposals, every internal vertex within a walk loses one of its two proposals. Since this holds for every walk a vertex is a part of, the number of its proposals halves. This does not hold for the endpoints of walks, so we will handle them separately. If we create long walks, we can achieve a better upper bound on the loss in potential $Q$ in each halving step. Creating longer walks is not feasible, since we need to communicate over them after every connecting step.

After bringing the maximum number of outgoing and incoming proposals down to a constant, we can bring it down further to exactly $1$ by letting each vertex first keep one incoming proposal and then keep a remaining outgoing proposal to a highest-degree neighbor. After all of this, we can prove that the potential is bounded by 
$$
Q \geq \frac{m}{2^{15}}~.
$$

Now, every vertex has at most one outgoing and at most one incoming proposal. Recall that the underlying graph is oriented according to degree, and a proposal can only go to a neighbor of equal or higher degree. Hence, the remaining proposals form directed paths that follow a non-decreasing degree order. We can easily color such paths with a constant number of colors in $O(\log^* n)$ rounds. We first add the last edge of each directed path to the matching, since the last node in the path can have the highest degree. Then, we iterate over the colors, accepting proposals whose endpoints are both still unmatched. This results in maximal matchings on these directed paths and we can show that
$$
2|N[F]| \geq Q \geq \frac{m}{3 \cdot 2^{15}}~.
$$

The remaining proposals in $F$ are node-disjoint, so we finalize them as the matching, and remove them along with their adjacent edges. This removes at least $m/(3 \cdot 2^{16})$ edges from the graph.

\subsection{Preference Lists} 

One of the main technical contributions of this approach is the construction of suitable preference lists $L_v$, one for each node $v$, such that \Cref{eq:sum,eq:inbetween} hold. Each preference list $L_v$ is a permutation of the neighbors of $v$ in the original graph $G$. Importantly, we compute these lists only once, before the first phase, and reuse them throughout the algorithm.

The lists $L_v$ determine which out-neighbors of $v$ receive its $P$ proposals in each phase. More precisely, each node $v$ with positive out-degree traverses $L_v$, skipping in-neighbors and matched nodes, and sends a proposal to each unskipped neighbor it encounters. If $v$ reaches the end of $L_v$ before all $P$ proposals have been sent, $v$ starts over from the beginning of $L_v$.

We say that a node $v$ \emph{underproposes} to $B$ if it has positive out-degree, at least half of its outgoing neighbors belong to $B$, but fewer than $P/8$ of its proposals go into $B$. We show that using the preference lists $L_v$, the degrees of the nodes that underpropose to $B$ sum to at most $m/4$, where $m$ denotes the number of edges in the current graph.

Crucially, this guarantee holds simultaneously for every induced subgraph $G[C]$ of $G$, with edges oriented according to the degrees in $G[C]$, and every target set $B \subseteq C$. In particular, it holds for the subgraph induced by the remaining unmatched nodes in each phase, even if changes in the degrees of these nodes cause some edges to reverse their orientation.

\paragraph{Lower bounding the potential.} 
To see how this property helps us establish that $Q = \Omega(m)$, we choose $B$ to be the set of nodes that receive fewer than $P$ proposals. The advantage of this choice is that every node outside $B$ contributes its entire degree to the potential as it receives $P$ proposals, whereas every proposal sent into $B$ is always received as these nodes are below their capacity $P$.

Now consider a node $v$ with positive out-degree that does not underpropose to $B$. If at least half of its outgoing neighbors are inside $B$, $v$ sends at least $P/8$ proposals into $B$, all of which are received. Recall that each proposal received by a node $w$ accounts for $d_w/P$ of the potential of $w$. Moreover, since edges are oriented towards nodes of equal or higher degree, each of these proposals contributes at least $d_v/P$ to the potential. Consequently, the proposals sent by $v$ into $B$ collectively account for a constant fraction of $d_v$ in the potential of their recipients.

If fewer than half of $v$'s outgoing edges lead into $B$, we charge one unit of potential to each outgoing edge $(v,w)$ with $w \notin B$. Since $w$ is saturated, its potential is exactly $d_w$.
Therefore, even if every incoming neighbor of $w$ charges one unit of its potential, we never exceed the potential of $w$.
In particular, this argument is independent of whether $v$ actually sends a proposal to $w$.

In either case, we can assign each node $v$ a share of the overall potential equal to a constant fraction of its out-degree, without double counting. Finally, since the degree sum of nodes that underpropose to $B$ is at most $m/4$, we can account for a constant fraction of all edges in this way, yielding $Q_P = \Omega(m)$.

\paragraph{Existence of preference lists.}
We construct the preference lists using the probabilistic method. Suppose each node independently samples a uniformly random permutation of its neighbors. Consider an arbitrary subset $C \subseteq V$ and suppose we execute the proposal procedure on the induced graph $G[C]$, orienting the edges according to some fixed ordering of $C$. For any fixed target set $B \subseteq C$, a standard concentration bound shows that the probability that a given node underproposes to $B$ is exponentially small in $P$.

However, we would like to obtain a guarantee that holds simultaneously for all possible choices of $B$ and $C$. We call a subset $C$ \emph{bad} if there exists an ordering of $C$ and a target set $B \subseteq C$ such that more than $|C|/16$ nodes in $C$ underpropose to $B$. We show that for a sufficiently large choice of $P \in O(\log n)$, the expected number of bad subsets of cardinality $k$ decreases exponentially in $k$. In particular, the expected total number of bad subsets is less than one, implying the existence of an assignment of preference lists for which no subset $C$ is bad.

\paragraph{Universal tables of candidate lists.}
While we could find such an assignment by exhaustive search given knowledge of the entire graph, gathering the entire graph may take considerably more than $O(\log n)$ rounds in the \local model. A natural approach would therefore be to let each node compute an assignment of preference lists for its $O(\log n)$-hop neighborhood. However, different neighborhoods may overlap, and the respective nodes may compute different preference lists for the same node. Combining these independently computed assignments does not provide the desired guarantees.

To overcome this difficulty, we prove the existence of a stronger combinatorial structure. Let $N$ be a polynomial upper bound on $n$ and the node identifiers. For each possible identifier $v \in [N]$, we construct a universal table $\mathcal L_v$ containing $N^3$ \emph{candidate lists}. Each candidate list is a permutation of $[N]$ that can be restricted to the actual neighborhood of $v$ to obtain a preference list.

These tables have the following property. For every graph $H$ with node identifiers in $[N]$, we can discard fewer than $N^2$ candidate lists from each table $\mathcal L_v$, obtaining subtables $\mathcal L_v(H)$ of \emph{permissible lists}. If each node $v$ independently chooses \emph{any} permissible list from $\mathcal L_v(H)$ as its preference list, then no subset $C \subseteq V(H)$ is bad. Importantly, the universal tables depend only on $N$, whereas the permissible subtables may depend on $H$.

We again prove the existence of these tables using the probabilistic method. For a fixed graph $H$, we call a selection of one candidate list per node in a subset $C \subseteq V(H)$ a \emph{bad selection} if this selection makes $C$ bad. Using our previous bound on the expected number of bad subsets, we show that even when sampling $N^3$ candidate lists per node, the expected number of bad selections for any fixed graph $H$ is small.
Building on this bound, we show that there exist universal tables $\mathcal L_v$ such that for every graph $H$ with node identifiers in $[N]$, there are at most $N^2-1$ pairwise disjoint bad selections.

For a given graph $H$, we can now eliminate all bad selections by discarding all candidate lists involved in a maximal collection of pairwise disjoint bad selections. By maximality, \emph{every} bad selection contains at least one of the discarded table entries. Since each bad selection contains at most one entry from each table, we discard at most $N^2-1$ candidate lists per table. Consequently, the resulting subtables $\mathcal L_v(H)$ still contain at least $N^3-N^2+1$ permissible lists each.

\paragraph{Deterministic construction in the \local model.}

Since the universal tables depend only on $N$, every node can independently compute the same tables by exhaustive search without any communication. Each node $u$ then gathers its $r$-hop neighborhood $B_{u,r}$ for a suitably chosen $r \in O(\log n)$, computes the permissible subtables $\mathcal L_v(B_{u,r})$ for all nodes $v$ in this neighborhood, and communicates the respective subtables to these nodes.

Recall that each permissible subtable excludes fewer than $N^2$ of the $N^3$ original candidate lists. Since each node has at most $N$ others in its neighborhood, the intersection of all permissible subtables it receives is nonempty. Hence, every node can deterministically choose a preference list that is permissible in every $r$-hop neighborhood containing it. The entire construction takes $O(\log n)$ rounds and is performed only once before the first phase of the algorithm.

The resulting preference lists guarantee that no subset $C$ contained in an $r$-hop neighborhood is bad. We then extend this local guarantee to arbitrary subsets $C \subseteq V$, losing only a factor of two when bounding the number of underproposing nodes (from $|C|/16$ to $|C|/8$).
However, even a small fraction of underproposing nodes could account for a large fraction of the total degree if these happen to be nodes of particularly high degree. We exploit the degree orientation to show that even among the high-degree nodes, the fraction of nodes underproposing to any given set $B$ remains small. This allows us to establish the desired degree-sum bound of $m/4$.

\section{The Algorithm}\label{sec:algorithm} 
The goal of this section is to prove our main result \Cref{thm:det-result}.
Let us start by giving an overview of the different steps in this process.

As already outlined in the high-level overviews in \Cref{sec:our-contributions,sec:technical-ow}, our overall algorithm starts with a preprocessing step in which each vertex computes its own preference list, which will be valid throughout the remainder of the algorithm.
The remainder of the algorithm consists of $O(\log n)$ steps, each of which we split into (the same) four algorithms.
We develop these algorithms, called \Cref{alg:init,alg:shortening,alg:commit,alg:fixing},  in \Cref{sec:init,sec:shortening,sec:commit,sec:fix}, respectively.
After developing these algorithms, we will prove \Cref{thm:det-result} in \Cref{sec:final-proof}.

\paragraph{The preprocessing step.}
Before turning our attention to \Cref{alg:init}, let us discuss the aforementioned preprocessing step.
The goal of this preprocessing step is to obtain a collection of preference lists, one per vertex, satisfying a certain combinatorial property.
However, this property is related to \Cref{alg:init}; hence we will provide a more in-depth consideration of the preprocessing step in \Cref{sec:init} after the introduction of \Cref{alg:init}.

\subsection{Initial Proposals} \label{sec:init}
In this section, we design and analyze \Cref{alg:init}.
The goal of \Cref{alg:init} is to compute a set of proposals such that the induced potential (which is formally defined after the algorithm) is lower bounded by a constant fraction of the number of edges.

\medskip
\begin{algobox}{Initial proposals}{alg:init}
	\begin{enumerate}[leftmargin=*]
        \item Let $K\gets 512$, \quad $P \gets \min\left\{ 2^q : q \in \mathbb{N}_0,\ 2^q \ge K \log_2 N \right\}$
		\item\label[algline]{alg:init-step2} For each edge $e=\{u,v\}$: If $d_u < d_v$, orient $u \to v$; if $d_u > d_v$, orient $v \to u$; if $d_u = d_v$, orient $e$ from the lower-ID endpoint to the higher-ID endpoint.
		\item\label[algline]{alg:init-step3} For each vertex $v$ with positive out-degree: Propose to the first $P$ out-neighbors according to preference list $L_v$ (skipping in-neighbors and already removed neighbors). If $v$ has at least one but fewer than $P$ out-neighbors, keep cycling through the list until $P$ proposals are reached, where multiple proposals to the same neighbor are considered to be numbered so that the copies are distinct. Nodes with out-degree zero send no proposals.
		\item\label[algline]{alg:init-step4} For each vertex $v$: If $v$ received at most $P$ proposals, accept all; if $v$ received more than $P$ proposals, accept an arbitrary subset of precisely $P$ of them.
	\end{enumerate}
\end{algobox}
\smallskip

Before analyzing \Cref{alg:init}, we return to the discussion of the preprocessing step.
As explained above, the goal of the preprocessing step is to obtain a collection of preference lists satisfying a certain property.
To describe this property, we need to define the notion of \emph{underproposing to a vertex set}.

\begin{definition}[Underproposing]
    \label{def:underproposing}
    Let $B \subseteq C \subseteq V$ and fix an arbitrary orientation of $G[C]$. Consider executing \Cref{alg:init-step3} of \Cref{alg:init} with some proposal limit $P$ on $G[C]$, with the preference lists $L_v$ restricted to the respective outgoing neighbors of each vertex $v \in C$. Proposals are counted before \Cref{alg:init-step4}.

    A vertex $v \in C$ \emph{underproposes to $B$} if all of the following conditions hold.
    \begin{itemize}
        \item[(i)] $v$ has positive out-degree,
        \item[(ii)] at least half of its outgoing neighbors belong to $B$, and
        \item[(iii)] fewer than $P/8$ of its $P$ proposals go to vertices in $B$.
    \end{itemize}

\end{definition}

Using this definition, we now state the key lemma for the preprocessing step.

\begin{lemma}
    \label{claim:anyB}
    There is a collection $(L_v)_{v \in V}$ of preference lists that can be computed deterministically in $O(\log n)$ rounds such that the following holds simultaneously for all $B \subseteq C \subseteq V$.
    Suppose we execute the proposal procedure (\Cref{alg:init}) on $G[C]$, orienting the edges according to the degrees in $G[C]$ and restricting the preference lists $L_v$ to the respective out-neighbors of each node $v \in C$. Let $A \subseteq C$ denote the set of nodes that underpropose to $B$ and $m_C = |E(G[C])|$. Then
    \[
        \sum_{v \in A} \deg_{G[C]}(v) \leq \frac{m_C}{4}~.
    \]
\end{lemma}

Note that the preprocessing step at the beginning of our overall algorithm will simply compute the collection of lists promised by \Cref{claim:anyB} to exist in $O(\log n)$ rounds.
We will dedicate \Cref{sec:preflist} to proving \Cref{claim:anyB}.

Now, let us return to \Cref{alg:init}.
Based on the proposals made by \Cref{alg:init}, we define the potential over all vertices:
$$
Q_P \coloneqq \sum_{v \in V} d_v \frac{x_v}{P}~,
$$
where $x_v$ is the total number of proposals received by $v$.
Next, we analyze the runtime of \Cref{alg:init} and bound $Q_P$ from below.

\begin{lemma} \label{lem:edgedrop1}
	\Cref{alg:init} terminates in $O(1)$ rounds, after which it holds that $Q_P \geq m/32$.
\end{lemma}

\begin{proof}
    From the description of \Cref{alg:init}, it follows straightforwardly that each of the four steps can be performed in a single round of the \local model, thereby implying the stated runtime. Now consider the potential $Q_P$ at the end of \Cref{alg:init}.
    
	In order to bound $Q_P$, we will upper bound the number of edges in the graph (ultimately as a function of $Q_P$). First, fix $B$ to be the set of vertices receiving fewer than $P$ proposals. Hence, every proposal sent to a vertex in $B$ survives, i.e., is not capped by the receiver. Outside of $B$, every recipient ends up with exactly $P$ incoming proposals (after capping). Let $Q_B$ and $Q_{\text{full}}$ be the contributions to $Q_P$ from vertices in $B$ and outside $B$, respectively. 
	
	We decompose the edges of the graph into those ending outside $B$ and those ending in $B$ (recall that the graph is directed after \Cref{alg:init-step2}). We upper bound both classes of edges, so that the sum of the two bounds is an upper bound on the total number of edges. First, let us consider edges ending outside $B$. The total number of edges ending outside $B$ is at most $\sum_{v \not\in B} d_v$, which is equal to $\sum_{v \not\in B} d_v \frac{x_v}{P} = Q_{\text{full}}$ as nodes outside $B$ have exactly $P$ incoming proposals. Now consider edges ending in $B$. We decompose the set of these edges further based on the starting vertex $w$ of such an edge. 
	\begin{itemize}
		\item \textit{Fewer than half of the outgoing neighbors of $w$ lie in $B$:} Since there are $m$ edges, the total number of these edges is bounded by $m/2$.
		\item \textit{At least half of the outgoing neighbors of $w$ lie in $B$, and $w$ underproposes to $B$:} By \Cref{claim:anyB}, the number of these edges is bounded by $m/4$.
		\item \textit{At least half of the outgoing neighbors of $w$ lie in $B$, and $w$ does not underpropose to $B$:} Let $S$ be the set of these vertices $w$ and let $x_y$ count proposals to $y \in B$. By the definition of $B$, each proposal sent by a vertex in $S$ to a vertex in $B$ is kept. By \Cref{def:underproposing}, each node $w \in S$ sends at least $P/8$ proposals to nodes in $B$. Since edges are oriented towards larger (or equally large) degrees, each proposal to $y$ contributes $d_y/P \geq d_w/P$ to $Q_B$. Hence,
		$$
		Q_B = \sum_{y \in B} d_y \frac{x_y}{P} = \sum_{y \in B} x_y \frac{d_y}{P} \geq \sum_{w \in S} \frac{P}{8} \cdot \frac{d_w}{P} = \frac{1}{8} \sum_{w \in S} d_w~,
		$$ 
		implying $\sum_{w \in S} d_w \leq 8Q_B$, which bounds the number of edges from a node in $S$ to a node in $B$.
	\end{itemize}
	
	Altogether, summing over all four cases, we obtain the bound
	$$
	m \leq Q_{\text{full}} + \frac{m}2 + \frac{m}4 + 8Q_B \leq \frac{3m}{4} + 8(Q_{\text{full}}+Q_B) = \frac{3m}{4} + 8Q_P~,
	$$
	implying $Q_P \geq m/32$.
\end{proof}

\subsection{Shortening the Proposal List} \label{sec:shortening}

In this section, we will carefully remove existing proposals such that in the end, every vertex will have a constant number of outgoing and incoming proposals, while we can still bound the potential by some constant fraction of $m$.

By \Cref{lem:edgedrop1}, every vertex has at most $P$ outgoing and $P$ incoming proposals. Recall that $P$ is of order $\log n$. Our aim is to remove most of the proposals such that every vertex retains at most $K$ outgoing and $K$ incoming proposals, where $K$ is a constant. We do this by iteratively halving the common upper bound on the number of outgoing and incoming proposals per vertex. Each halving step can be performed in $O(\log \log n)$ rounds, and $O(\log \log n)$ halving steps will suffice, resulting in an $O(\log^2 \log n)$ round complexity.

By \Cref{lem:edgedrop1}, the current potential, i.e., the potential after executing \Cref{alg:init}, is $Q_P \geq m/32$. The subscript in the potential refers to the \emph{proposal limit} of every vertex, i.e., the maximum number of outgoing and incoming proposals for every vertex. Let us set $R = P$ and switch to $Q_R$ instead of $Q_P$.

In each \emph{halving iteration}, the goal is to halve the proposal limit, i.e., to reduce it from $R$ to $R/2$, by removing proposals in a way that ensures that the new proposal limit $R/2$ is obeyed.
The key observation here is that if every node lost exactly half of its incoming proposals and the proposal limit were halved, then
\begin{equation} \label{eq:halving}
	\frac{x_v/2}{R/2} = \frac{x_v}{R}~,
\end{equation}

where $x_v$ is the number of incoming proposals at vertex $v$. If the above were to happen, the new potential $Q_{R/2}$ would be exactly the same as $Q_R$. Observe that in order for the calculations above to work, we only need to halve the incoming proposals. However, we will also have to halve the limit on the outgoing proposals to ensure a sufficiently large lower bound on the potential later on. 

The difficulty in halving the limits on outgoing and incoming proposals lies in the dependencies among neighboring vertices.
In order to satisfy both limits simultaneously, we may have to remove more than half of the incoming proposals of some vertices. This, in turn, may result in potential $Q_{R/2}$ being smaller than $Q_{R}$. However, we will prove that the resulting loss in potential is manageable. In particular, we will prove that after repeating these halving iterations until $R=K$, the total loss in potential is at most some sufficiently small constant fraction of $m$.

Our approach for one halving iteration is as follows. We split every vertex $v$ into two copies, with the \emph{sender} corresponding to $v$'s outgoing proposals and the \emph{receiver} corresponding to $v$'s incoming proposals. This makes the algorithm easier to define, even though both copies are managed by the original vertex.
At each sender, arrange its proposals into disjoint pairs arbitrarily. Note that two proposals to the same receiver may be paired. If there is an odd number of proposals, set aside the leftover proposal for now. View each pair as a walk: for example, $x-v-y$, where $v$ has proposals to both $x$ and $y$. The walks are \emph{marked} at their higher-degree endpoint, breaking ties arbitrarily. 

All walks are initially of length 2.
To obtain longer walks, the idea is to iteratively connect walks at the \emph{receivers}.
Two walks can be connected at a receiver $u$ when $u$ is marked by both as the higher-degree endpoint.
Concretely, each receiver $u$ groups the walks for which $u$ is the marked endpoint into pairs and connects, for each such pair, the two respective walks, again marking the higher-degree endpoint.
If the number of such walks is odd, precisely one walk is not paired by $u$ and left unchanged.
Then this entire process is iterated $\Theta(\log \log \log n)$ times, resulting in walks of length $O(\log \log n)$.
After the last iteration, we communicate across the walks and keep alternating proposals, removing the other proposals.
Finally, the senders restore the leftover proposals set aside before pairing proposals into length-2 walks, which then form, together with the proposals retained in the iterative process, our current set of proposals.
In a last step, all receivers that have more than $R/2$ incoming proposals reduce this number to precisely $R/2$ by (arbitrarily) removing incoming proposals.

\paragraph{Why does the limit $R$ on the proposal lists at least halve?}
For the final walks, we only keep alternating edges. Hence, at each internal occurrence on a walk, a sender or receiver loses exactly one of the two incident proposals on this walk. This holds for all walks they are part of. Let us argue further about senders and receivers separately. A sender cannot be an endpoint of a walk by construction, so that is not an issue. However, a sender may end up restoring a leftover proposal. Observe that the proposal limit is $R$, which will always be a power of two. Hence, if a sender initially had an odd number of proposals and has to restore one, the final count will nevertheless be at most $R/2$. 

Receivers, on the other hand, may be endpoints of walks. For them, it is indeed true that many of their proposals might survive. However, this is in some sense a desirable scenario, and we enforce halving by manually dropping all but $R/2$ proposals, as described.

\paragraph{How does the potential decrease?}
Recall that the potential only counts over incoming proposals, so we only need to argue about the receivers. Again, for the final walks, we only keep alternating edges. Hence, internal receivers lose at most half of their proposals, but their contribution to the potential remains the same by the argument in \Cref{eq:halving}. The only receivers for which this does not hold are the endpoints of the walks, which may lose too many proposals in the process. This is precisely the source of the error we accumulate in the potential when halving proposals and proposal limits. This error is large when there are many short walks, since then there are more endpoints in total, and the error is small when there are few long walks. This is the tradeoff we need to manage: connecting walks until they are long mitigates potential loss, but increases the cost of communicating over long walks for coordination. 

\bigskip
\noindent We now make the algorithm design and analysis more formal.
Recall that $K = 512$ and $P = \min\left\{ 2^q : q \in \mathbb{N}_0,\ 2^q \ge K \log_2 N \right\}$, and that a vertex acts both as a sender and as a receiver. A sender can have two outgoing proposals to the same receiver, in which case we distinguish between the two by proposal number. 
Next, we give the formal algorithm for removing proposals. 

\medskip
\begin{algobox}{Shortening proposal lists}{alg:shortening}
	\begin{enumerate}[leftmargin=*]
		\item Let $t\gets\log_2 P$, \quad $h\gets\lceil\log_2(Kt)\rceil$, \quad $R\gets P$;
		\item While $R>K$:
		\begin{enumerate}
			\item\label[algline]{item:initial-pairing} For each sender $v$: Pair outgoing proposals in arbitrary order. Set aside any leftover. Define a walk $x- v- y$ for each proposal pair $(v\to x,v\to y)$, allowing $x=y$.\;		
			\item\label[algline]{item:step-b} For each $i = 1,\dots,h$:
			\begin{enumerate}
				\item\label[algline]{item:step-b-mark} For every walk: Exchange the degrees along the walk and mark the higher-degree endpoint, breaking ties by  receiver ID and then by proposal number.
				\item\label[algline]{item:step-b-join} For every receiver $y$: Pair any two walks with a marked endpoint at $y$ until there are no marked endpoints at $y$ or there is exactly one left over.
				\item Erase all marks.
			\end{enumerate}
			\item For each final walk: Keep alternating edges and discard the rest. The endpoint with the highest ID decides the parity, breaking ties by proposal number.
			\item Restore the leftover proposals from \Cref{item:initial-pairing}.
            \item For each receiver $v$: If $v$ has more than $R/2$ proposals, keep any $R/2$ of them, and discard the rest. 
			\item\label[algline]{item:halve-R} $R\gets R/2$.
		\end{enumerate}
	\end{enumerate}
\end{algobox}
\smallskip

Consider any halving iteration, i.e., any while-loop iteration of \Cref{alg:shortening}.
Let $R$ be the parameter used in that iteration, i.e., the $R$ we will consider throughout the section is the $R$ from the beginning of the considered while loop. Write $x_y$, resp.\ $x'_y$, for the number of incoming proposals at receiver $y$ at the beginning, resp.\ the end, of the iteration. Among the $x_y$ incoming proposals at the beginning of the iteration,
\begin{itemize}
	\item $s_y$ were set aside by their senders ($s_y$ may exceed 1, since many neighbors might have set aside their proposal to $y$),
	\item $e_y$ are the endpoint proposals of the final walks, counting both ends of a walk if they coincide at $y$,
	\item $x_y-(s_y+e_y)$ are internal proposals of some walks.
\end{itemize}

Keeping the above definitions in mind, let us prove the following lemma, which constitutes our first step for showing that the potential does not drop too much in each iteration of \Cref{alg:shortening}.

\begin{lemma} \label{lem:oneiter}
	After every iteration of \Cref{alg:shortening}, it holds that $Q_{R/2} \geq Q_R - \frac{1}{R} \sum_y d_y e_y$.
\end{lemma}

\begin{proof}
	Consider a receiver $y$ after one iteration of \Cref{alg:shortening}. For every walk on which $y$ is an internal receiver, exactly one of the two incident proposals survives. Even if every end-of-walk proposal is lost, $y$ retains at least
	$$
	s_y + \frac{x_y-(s_y+e_y)}{2} = \frac{x_y+s_y-e_y}{2} \geq \frac{x_y-e_y}{2}
	$$
	incoming proposals. Since $x_y\leq R$, it holds that $(x_y-e_y)/2 \leq x_y/2 \leq R/2$, so $x'_y \geq (x_y-e_y)/2$ even after capping the proposals at $R/2$.  Hence,
	\begin{equation*}
		Q_{R/2} \geq \sum_y d_y \frac{(x_y-e_y)/2}{R/2} = \sum_y d_y \frac{x_y}{R} - \sum_y d_y \frac{e_y}{R} = Q_R - \frac{1}{R} \sum_y d_y e_y~. \qedhere
	\end{equation*}
\end{proof}

What \Cref{lem:oneiter} tells us is that once the walks have been constructed and alternating proposals discarded, we have a bound on the loss of potential, which is governed by the number of walk endpoints at each receiver, weighted by their degree. This is the reason for marking the higher-degree endpoints of walks and connecting walks at marked endpoints in \Cref{alg:shortening}, since this prevents walks from ending at the highest-degree vertices. The aim now is to refine the bound on $Q_{R/2}$ into something without the sum over all vertices. We will argue that at the end of an iteration, the degree sum of the walk endpoints is sufficiently small. For simplicity, define $L := 2^h$.

\begin{lemma} \label{lem:half}
	After every iteration of \Cref{alg:shortening}, it holds that $Q_{R/2} \geq Q_R - 2m/L - 4m/R$.
\end{lemma}

\begin{proof}
	For $0 \leq i \leq h$, let $H_i$ be the sum of the degrees of walk endpoints after exactly $i$ connecting steps of \Cref{item:step-b}. In particular, we count both endpoints of every walk, possibly counting the same vertex multiple times if it is an endpoint of multiple walks. More formally, define $H_i=\sum_{y \in V} d_y e_y$, where $e_y$ is the number of walks ending at vertex $y$ after $i$ connecting steps.
	
	In order to derive a bound for $H_{i+1}$, we analyze what kind of endpoints remain after executing connecting step $i+1$ of \Cref{item:step-b}. Since we mark the higher-degree endpoints in \Cref{item:step-b-mark}, the unmarked endpoints contribute at most $H_i/2$ to $H_{i+1}$. All paired marked endpoints become internal. Hence, after \Cref{item:step-b-join}, at most one marked endpoint per receiver remains unpaired. Therefore, the remaining marked endpoints contribute at most $\sum_{y \in V} d_y=2m$ to $H_{i+1}$. We conclude that, after connecting step $i+1$ of \Cref{item:step-b}, it holds that
	$$
	H_{i+1} \leq H_i/2 + 2m~.
	$$
	
	There are $h$ connecting steps in total, so
	$$
	H_h \leq \frac{H_0}{2^h} + 2m \sum_{i=0}^{h-1} 2^{-i} \leq \frac{2mR}{L} + 4m~,
	$$
	since $H_0$ is at most the sum of the degrees of the nodes multiplied by the upper bound $R$ on the number of incoming proposals. Plugging the obtained bound for $H_h$ into \Cref{lem:oneiter}, we arrive at
	\begin{equation*}
		Q_{R/2} \geq Q_R - \frac{2m}{L} - \frac{4m}{R}~. \qedhere
	\end{equation*}
\end{proof}

Next, we bound the runtime of \Cref{alg:shortening} and the potential at the end of \Cref{alg:shortening}.

\begin{lemma} \label{lem:edgedrop2}
	\Cref{alg:shortening} terminates in $O(\log^2 \log n)$ rounds, after which the potential $Q_K$ satisfies $Q_K \geq m/64$ and, for each vertex, both the number of outgoing proposals and the number of incoming proposals are bounded above by $K$.
\end{lemma}

\begin{proof}
	Recall that the parameters of \Cref{alg:shortening} are chosen as follows.
	\begin{itemize}
		\item $K=512$: The final upper bound for outgoing and incoming proposals.
		\item $t=\log P$: An upper bound on the number of halving iterations, since $P$ is the initial upper bound on the number of outgoing and incoming proposals.
		\item $h=\lceil \log (Kt) \rceil$: The number of connecting steps (\Cref{item:step-b}) in each iteration.
		\item $L=2^h$: The maximum factor by which the lengths of walks can increase over $h$ connecting steps. Since initially every walk is of length $2$, the resulting walks have length at most $2L$. 
	\end{itemize}
	
	In every iteration, each walk is initially of length 2, and its length at most doubles in every connecting step (\Cref{item:step-b}) until reaching length at most $2L$. For every connecting step, we need to communicate over the whole length of the walks in order to mark the correct endpoints. Hence, one iteration terminates after at most
	$$
	2+4+8+\dots+2L \leq 4L = 4\cdot 2^h = O(\log \log n)
	$$
	rounds. Since the number of iterations is at most $t=\log P = O(\log \log n)$, \Cref{alg:shortening} terminates after $O(\log^2 \log n)$ rounds in total.
    
    From the recurrence in \Cref{lem:half}, we obtain
	\begin{align*}
		Q_{K} &\geq Q_P - \frac{2m t}{L} - \frac{4m}{K} \sum_{i=1}^t 2^{-i} \geq Q_P - \frac{2m t}{Kt} - \frac{4m}{K} \geq \frac{m}{32} - \frac{6m}{K} \geq \frac{m}{64}~,
	\end{align*}
    where we make use of \Cref{lem:edgedrop1} in the second-to-last inequality.

    Moreover, the fact that both the outgoing and the incoming proposal
    counts are bounded above by $K$ follows directly from the condition of the while loop in \Cref{alg:shortening}.
    \qedhere
\end{proof}

We conclude the section with an observation that if we sum the degrees of all vertices that have at least one incoming proposal, this sum is also at least $m/64$. We will use this argument in the following section.

\begin{observation} \label{obs:final}
	After \Cref{alg:shortening} terminates, the degrees of the vertices with at least one incoming proposal add up to at least $m/64$.
\end{observation}

\begin{proof} 
	By \Cref{lem:edgedrop2},
	$$
	\frac{m}{64} \leq Q_K = \sum_{v \in V} d_v \frac{x_v}{K} \leq \sum_{v \in S} d_v~,
	$$
	where $x_v\leq K$ is the number of incoming proposals at vertex $v$ and the set $S$ includes every vertex with at least one incoming proposal.
\end{proof}

\subsection{Committing to Proposals} \label{sec:commit}

Every vertex now has at most $K$ (i.e., constantly many) outgoing and incoming proposals and by \Cref{lem:edgedrop2} the potential of the proposals is $Q_K \geq m/64$. The remaining algorithmic step is simple. We again split every vertex into two copies: a \emph{sender} and a \emph{receiver} as defined in \Cref{sec:shortening}.

Each receiver keeps one proposal and removes the rest, communicating its decision to the corresponding neighbors. Each sender may have some number of proposals left, out of which it keeps the one to the receiver with the largest degree and removes the rest, communicating its decision to the corresponding neighbors.

\medskip
\begin{algobox}{Committing to proposals}{alg:commit}
	\begin{enumerate}[leftmargin=*]
		\item\label[algline]{alg3-line1} For each receiver: Keep an arbitrary incoming proposal, if one exists, and discard the rest.
		\item\label[algline]{alg3-line2} For each sender: Keep the outgoing proposal to the highest-degree receiver, if one exists, and discard the rest.
	\end{enumerate}
\end{algobox}
\smallskip

\begin{lemma} \label{lem:edgedrop3}
	\Cref{alg:commit} terminates in $O(1)$ rounds, after which every vertex has at most one outgoing and at most one incoming proposal, and the degrees of the vertices with an incoming proposal add up to at least $m/(64K)$.
\end{lemma}

\begin{proof}
	The runtime bound and the fact that every vertex has at most one outgoing and at most one incoming proposal follow directly from the design of \Cref{alg:commit}. At the start of \Cref{alg:commit}, by \Cref{obs:final}, the sum of the degrees of the vertices with at least one incoming proposal is at least $m/64$. After the receivers have kept one proposal and removed the rest (\Cref{alg3-line1}), this bound still holds, since no receiver loses all of its proposals. 
	
	After every sender keeps its highest-degree proposal (\Cref{alg3-line2}), this bound becomes $m/(64K)$: every sender has at most $K$ proposals, and it keeps the one with the largest degree, so the degrees of the vertices with an accepted incoming proposal add up to at least $m/(64K)$.
\end{proof}

\subsection{Computing the Matching} \label{sec:fix}

By \Cref{lem:edgedrop3}, at this point every vertex has at most one incoming and at most one outgoing proposal. Recall that vertices could only propose to out-neighbors, i.e., to neighbors with the same or larger degree (with ties broken by ID). Hence, proposals form directed paths with non-decreasing degrees; in particular there can be no cycles. What remains is to find a maximal matching along these paths.

Observe that the last endpoint of each path can have a significantly larger degree than any other vertex in said path. So merely choosing a maximal matching on the path could lose that high-degree node. Hence, we first add the last edge of every path manually. Then, we color each path with a constant number of colors, and iterate over the colors to add edges to the matching.

\medskip
\begin{algobox}{Computing the matching}{alg:fixing}
	\begin{enumerate}[leftmargin=*]
		\item Initialize $M\gets\emptyset$\;
		\item Add the last edge of each path to $M$.
		\item Color each path with $C=O(1)$ colors using Cole-Vishkin's algorithm~\cite{cole-vishkin-1986-deterministic-coin-tossing-with}.
		\item\label[algline]{alg4-loop} For each color $i=1,\dots,C$:
		\begin{enumerate}
			\item On each path, all unmatched vertices colored $i$ add their outgoing proposal to $M$ if the other endpoint is also unmatched.
		\end{enumerate}
		\item Return $M$.
	\end{enumerate}
\end{algobox}
\smallskip

\begin{lemma} \label{lem:edgedrop4}
	\Cref{alg:fixing} terminates in $O(\log^*n)$ rounds and produces a matching $M$ such that removing the edges in $M$ along with their adjacent edges removes at least $m/(384K)$ edges from the graph.
\end{lemma}

\begin{proof}
	Adjacent edges can never be added to the matching in \Cref{alg4-loop}, since neighboring vertices have different colors and edge $(v,u)$ is added to the matching only if nodes $v$ and $u$ are still unmatched. Three consecutive edges of a path cannot all be non-matched, since if they were, the middle edge would have been added during \Cref{alg4-loop}. Additionally, the last edge of the path is matched. Thus, every skipped edge has a matched edge one or two edges ahead of it.
	
	Recall that the proposal paths are directed in non-decreasing degree order. For every edge $(v,y)$, assign it weight $d_y$. By \Cref{lem:edgedrop3}, we know that the weight over all paths is at least $m/(64K)$. Consider the set of matched edges along the path. Group each matched edge together with the unmatched edges immediately before it, stopping at the previous matched edge or at the start of the path. This accounts for every edge once. Each group has at most three edges, and its last edge is at least as heavy as any other in the group. Hence, the last edge has weight at least one third of the weight of the group. Therefore, the weight of the matching $M$ is at least $m/(64K) \cdot 1/3 = m/(192K)$. By construction, this is a lower bound on the sum of the degrees of vertices with incoming proposals that were added to the matching. This implies the $m/(384K)$ bound on the number of removed edges stated in the lemma, since summing degrees can double-count edges.
    
    For the runtime claim, it suffices to observe that the only part of \Cref{alg:fixing} with non-constant runtime is the execution of Cole-Vishkin's algorithm, which can be performed in $O(\log^* n)$ rounds~\cite{cole-vishkin-1986-deterministic-coin-tossing-with}.
\end{proof}

\subsection{Maximal Matching in Nearly-Logarithmic Time}\label{sec:final-proof}

Now, we are finally set to prove \Cref{thm:det-result}, which we restate here for convenience.

\detresult*

\begin{proof}
	Consider a graph $G=(V,E)$ with $n$ vertices and $m$ edges. Each vertex starts by computing its own preference list in $O(\log n)$ rounds, by \Cref{claim:anyB}. We do this only once for the entire algorithm. 
    
    Consider running \Cref{alg:init,alg:shortening,alg:commit,alg:fixing}. By \Cref{lem:edgedrop1,lem:edgedrop2,lem:edgedrop3,lem:edgedrop4}, this results in a matching $M$ such that $|N[M]| \geq m/(384K) = m/(384\cdot512)$ in $O(\log^2 \log n) +  O(\log^*n) = O(\log^2 \log n)$ rounds. Removing edges $N[M]$ from the graph removes a constant fraction of edges. Repeating \Cref{alg:init,alg:shortening,alg:commit,alg:fixing} sequentially $O(\log n)$ times results in a maximal matching with the desired round complexity. 
\end{proof}

\section{Computing Preference Lists} \label{sec:preflist}

The goal of this section is to prove \Cref{claim:anyB}. Throughout this section, we represent the preference list $L_v$ of a node $v$ as a permutation of $[N]$, where $N$ is a polynomial upper bound on $n$ and the node identifiers. By restricting $L_v$ to the identifiers of the current out-neighbors of $v$, we obtain the ordered list of out-neighbors required by the proposal procedure (\Cref{alg:init}). Whenever we refer to the proposal procedure on a graph with a given orientation, we consider the execution of \Cref{alg:init-step3} of \Cref{alg:init} with respect to this particular orientation.

We show that each node $v$ can deterministically compute such a preference list $L_v$ in $O(\log n)$ rounds, such that the nodes that underpropose to any given set $B$ have small aggregate degree. Importantly, the same preference lists provide this guarantee for every induced subgraph of $G$ with its corresponding degree orientation.
We first use the probabilistic method to establish the existence of suitable preference lists. To this end, suppose that each node $v$ independently samples a uniformly random permutation $L_v$ of $[N]$. Observe that restricting $L_v$ to any fixed subset of $[N]$ induces a uniformly random permutation of that subset, in particular the set of out-neighbors of $v$ for any fixed subset $C \subseteq V$ and any fixed orientation of $G[C]$.

\subsection{Existence of Preference Lists}

We begin by bounding the probability that all nodes in a given subset $X \subseteq C$ underpropose to a given set $B \subseteq C$.

\begin{lemma}
    \label{lem:underpropose_a}
    Let $B \subseteq C \subseteq V$, fix an arbitrary orientation of $G[C]$, and let $P$ be the number of proposals. Suppose each node $v$ independently samples a uniformly random permutation $L_v$ of $[N]$. We execute the proposal procedure on $G[C]$ with the given orientation. For any fixed $X \subseteq C$, let $E_X$ be the event that all nodes in $X$ underpropose to $B$. Then
    \[
        \Pr[E_X] \leq 2^{-P|X|/4}~.
    \]
\end{lemma}

\begin{proof}
    We want to upper bound the probability of the event $E_v$ that $v$ underproposes to $B$. As $v$ can underpropose to
    $B$ only if it has positive out-degree and at least half of
    its out-neighbors belong to $B$, we assume that this is
    the case. If $v$ has fewer than $P$ out-neighbors, it proposes to each at least once, cycling through $L_v$ until it has sent $P$ proposals. 
    
    We observe that at least $P/2$ samples must be concentrated in complete traversals through the list since there is at least one complete traversal, so the final incomplete traversal covers at most $P/2$ list entries. Since at least half of the out-neighbors on the list are from $B$, at least $P/4$ of the samples will hit $B$ via those full traversals. Therefore, this case is covered as well and we may also assume that the out-degree of $v$ is at least $P$.

    Since $L_v$ is a uniform random permutation, we can view the proposals as $P$ uniformly random draws from $v$'s out-neighbors without replacement. Let $Y_v$ denote the number of proposals that $v$ sends into $B$. Assuming that $v$ has at least $P$ out-neighbors, at least half of which belong to $B$, we have $\mathbb E[Y_v]\geq P/2.$
    By Hoeffding's inequality for sampling without replacement,
    \[
    \begin{aligned}
    \Pr[E_v] & \leq \Pr[Y_v<P/8] \\
    & \leq \Pr[Y_v\leq\mathbb E[Y_v]-3P/8] \\
    &\leq \exp\big(-\tfrac{2(3P/8)^2}{P}\big)\\
    &=e^{-9P/32} \leq 2^{-P/4}~.
    \end{aligned}
    \]
    Since the events $E_v$ depend only on $L_v$, the events are mutually independent. Thus, 
    \[
        \Pr[E_X]=\prod_{v\in X}\Pr[E_{v}]\leq 2^{-P|X|/4}~. \qedhere
    \]
\end{proof}

We call a subset $C \subseteq V$ bad if there exist a set $B \subseteq C$ and an acyclic orientation of $G[C]$ such that more than $|C|/16$ vertices in $C$ underpropose to $B$.

\begin{definition}[Bad subset]
    \label{def:bad_subset}
    Let $C \subseteq V$ and fix a preference list $L_v$ for each node $v \in C$. We call $C$ \emph{bad} if there exist a set $B \subseteq C$ and an acyclic orientation of $G[C]$ such that, with respect to this orientation and the given preference lists, more than $|C|/16$ nodes in $C$ underpropose to $B$ according to \Cref{def:underproposing}.
\end{definition}

Next, we bound the expected number of bad subsets $C \subseteq V$ of any given cardinality under a single random assignment of preference lists. To this end, we need to account for all choices of $B \subseteq C$ and all acyclic orientations of $G[C]$.

Restricting ourselves to acyclic orientations is crucial, since it allows us to consider only ordered subsets $C$ of $V$, of which there are at most $n^{|C|}$ for any fixed cardinality of $C$. Allowing arbitrary orientations of $G[C]$ would give rise to as many as $2^{\Theta(|C|^2)}$ choices even for a fixed subset $C$. This is important since, for $P=\Theta(\log n)$ and $|X|>|C|/16$, the probability bound obtained in \Cref{lem:underpropose_a} decreases exponentially in $|C|\log n$.

\begin{lemma}
    \label{lem:underpropose_b}
    Let $G=(V,E)$ be an undirected graph and let $P$ be the number of proposals. Suppose each vertex $v$ independently samples a uniformly random permutation $L_v$ of $[N]$.
    For any $k \in [n]$, let $Z_k$ denote the number of bad subsets of $V$ with cardinality $k$. Then
    \[
        \mathbb{E}[Z_k]
        \leq (4n \cdot 2^{-P/64})^k~.
    \]
\end{lemma}

\begin{proof}
    Fix any $k \in [n]$. We first account for all choices of $C \subseteq V$ with $|C|=k$ and acyclic orientations of $G[C]$, all $B \subseteq C$ and all $X \subseteq C$ with $|X| > |C|/16$. Importantly, since every acyclic orientation admits a topological ordering, the number of choices of $C$ and acyclic orientations of $G[C]$ can be bounded by the number of ordered subsets of $V$ of cardinality $k$, which is at most $n^k$. Thus the number of these combinations
    can be upper bounded by $n^k \cdot 2^k \cdot 2^k = (4n)^k$.
    For any fixed combination of the above choices, we can apply \Cref{lem:underpropose_a} to obtain
    \[
        \Pr[E_X] \leq 2^{-P|X|/4}
        \stackrel{|X| > k/16}{\leq} 2^{-Pk/64}~.
    \]

    Observe that a subset $C$ is bad if and only if there exists an acyclic orientation of $G[C]$ and sets $B,X \subseteq C$ with $|X| > |C|/16$ such that $E_X$ occurs. By linearity of expectation and a union bound over these choices for each $C$, we obtain
    \[
        \mathbb{E}[Z_k]
        = \sum_{\substack{C \subseteq V \\ |C|=k}}
        \Pr[C \text{ is bad}]
        \leq (4n)^k 2^{-Pk/64}
        = (4n \cdot 2^{-P/64})^k~. \qedhere
    \]
\end{proof}

For a sufficiently large choice of $P \in O(\log n)$, summing the bounds from \Cref{lem:underpropose_b} over all cardinalities $k \in [n]$ gives a geometric series whose sum is less than one. Hence, the expected total number of bad subsets is less than one, implying that there exists an assignment of preference lists $L_v$ to the vertices $v \in V$ such that no subset $C \subseteq V$ is bad, i.e., at most $|C|/16$ nodes underpropose to $B$.

Using the lemma above, we can in fact prove the existence of a much stronger structure. First, recall that $N$ is a polynomial upper bound on $n$ and the node identifiers, so we can interpret a preference list as a permutation of $[N]$, which a given node $v$ restricts to its actual neighbor identifiers. We show that there exist large universal tables of \emph{candidates} for preference lists $\mathcal L_v = \big(L_{v,i}\big)_{i \in[N^3]}$, one such table for each possible node identifier $v \in [N]$.

These tables $\mathcal L_v$ have the following property. For every graph $H$ with node indices in $[N]$, we can discard a small number of candidate lists from $\mathcal L_v$ to obtain a subtable $\mathcal L_v(H) \subseteq \mathcal L_v$ of \emph{permissible} preference lists, such that if every node picks \emph{any} $L \in \mathcal{L}_v(H)$, then this assignment of preference lists has no bad subset $C \subseteq V(H)$. Importantly, the universal tables $\mathcal{L}_v$ depend only on $N$, whereas the permissible tables $\mathcal{L}_v(H)$ depend on $H$.

We prove the existence of the universal tables using the probabilistic method. For each identifier $v \in [N]$, we construct a table $\mathcal L_v = \big(L_{v,i}\big)_{i \in [N^3]}$ by sampling each entry independently and uniformly at random from the permutations of $[N]$. Recall that we may interpret $L_{v,i_v}$, which is a permutation of $[N]$, as an actual preference list of $v$ by restricting it to the respective neighborhoods of $v$ in $H$. Throughout the following, we assume that $P \geq 512\log_2 N$ and $N \geq 2$ and we use the same value of $P$ for every graph $H$ with $V(H) \subseteq [N]$ considered in the following. We start with the following definition.

\begin{definition}[Bad Selection]
    \label{def:bad_selection}
    Let $H$ be a graph with $V(H) \subseteq [N]$. Let $C \subseteq V(H)$, and let $i_v \in [N^3]$ for each $v \in C$. Consider the set of table entries $W = \{(v,i_v) \mid v \in C\}$.
    We call $W$ a \emph{bad selection} for $H$ if $C$ is bad (cf.\ \Cref{def:bad_subset}) when each node $v \in C$ uses the candidate list $L_{v,i_v}$ restricted to its neighbors in $H$ as its preference list.
\end{definition}

Intuitively, a bad selection corresponds to a selection of candidate lists $L_{v,i_v} \in \mathcal L_v$ for nodes $v \in C$ such that more than $|C|/16$ nodes in $C$ underpropose to some set $B \subseteq C$ in the proposal process.
Our goal is to obtain subtables $\mathcal L_v(H)$ of permissible lists such that no selection of those lists is a bad selection for $H$. We first bound the expected number of bad selections in the randomly determined $\mathcal L_v$.

\begin{lemma}
    \label{lem:expected_bad_selections}
    For any fixed graph $H$ with $V(H) \subseteq [N]$, the expected number of bad selections for $H$ is less than $1/2$.
\end{lemma}

\begin{proof}
    Let $Y_k$ denote the number of bad selections $W$ of cardinality $|W| = k$, which is equal to the cardinality of the corresponding bad subset $C$. For any subset $C$ of cardinality $k$, there are $(N^3)^k$ ways of choosing one preference list for each node in $C$. Observe that preference list $L_{v,i_v}$ assigned to $v$ by $W$ induces an independent uniformly random permutation of $v$'s neighborhood.
    Recall that $Z_k$ denotes the number of bad subsets of cardinality $k$ when each node independently samples a single uniformly random preference list. By linearity of expectation and \Cref{lem:underpropose_b}, we obtain    
    \begin{align*}
        \mathbb{E}[Y_k]
        &= N^{3k} \cdot \mathbb{E}[Z_k] \\
        &\leq N^{3k} \cdot (4|V(H)| \cdot 2^{-P/64})^k \\
        &\leq (4N^4 \cdot 2^{-P/64})^k~.
    \end{align*}    
    We use $P \geq 512\log_2 N$ and $N \geq 2$ to bound the expected total number of bad selections by
    \[
        \sum_{k=1}^{|V(H)|} \mathbb{E}[Y_k] \leq \sum_{k=1}^{N} (4N^4 \cdot 2^{-P/64})^k \leq \sum_{k=1}^{N} (4/N^4)^k < \frac{1}{2}~.\qedhere
    \]
\end{proof}

\Cref{lem:expected_bad_selections} already implies that for any fixed graph $H$, there exists a collection of tables without any bad selections for $H$. However, these tables may depend on $H$.

Our goal is to obtain universal tables that can be used for any graph $H$ with node identifiers in $[N]$. To this end, we relax our requirement and allow bad selections to exist, provided that there are sufficiently few pairwise disjoint bad selections. As we will see later, this allows us to eliminate all bad selections by discarding only a small fraction of the candidate lists from each table.

\begin{lemma}
    \label{lem:disjoint_bad_selections}
    For any fixed graph $H$ with $V(H) \subseteq [N]$, the probability that there exist $N^2$ pairwise disjoint bad selections for $H$ is less than $2^{-N^2}$.
\end{lemma}

\begin{proof}
    Throughout this proof, let $W$ range over all sets of table entries of the form $W = \{(v,i_v) \mid v \in C\}$ for some nonempty $C \subseteq V(H)$ and some choice of indices $i_v \in [N^3]$ for each $v \in C$.

    Observe that whether a set of table entries $W$ is a bad selection depends only on the candidate lists specified by $W$. Since all table entries are sampled independently, the events that pairwise disjoint sets of table entries are bad selections are mutually independent. In particular, two disjoint bad selections may contain candidate lists of the same node, provided that these lists have different indices.

    Let $p_W$ denote the probability that a given set of table entries $W$ is a bad selection. By linearity of expectation and \Cref{lem:expected_bad_selections}, we have
    \[
        \sum_W p_W = \sum_{k=1}^{|V(H)|} \mathbb{E}[Y_k] < \frac{1}{2}~,
    \]
    where the sum on the left-hand side ranges over all possible choices of $W$.
    
    For any fixed collection of pairwise disjoint sets of table entries $W_1,\dots,W_{N^2}$, the probability that all of them are bad selections is $\prod_{j=1}^{N^2} p_{W_j}$ by independence. Taking a union bound over all such ordered tuples, the probability that there exist $N^2$ pairwise disjoint bad selections is at most
    \[                  \sum_{\substack{W_1,\dots,W_{N^2}\\
                        \text{pairwise disjoint}}}
        \prod_{j=1}^{N^2} p_{W_j}
        \leq \sum_{W_1}\cdots\sum_{W_{N^2}}
        \prod_{j=1}^{N^2} p_{W_j} 
        = \prod_{j=1}^{N^2} \Big(\sum_{W_j} p_{W_j}\Big) 
        = \Big(\sum_W p_W\Big)^{N^2} 
        < 2^{-N^2}~.
    \]
    Here, the first inequality follows from dropping the restriction that the sets $W_1,\dots,W_{N^2}$ are pairwise disjoint, since all summands are nonnegative. The subsequent equality follows from the distributive law.
\end{proof}

\subsection{Universal Tables of Candidate Lists}

We are now ready to prove the existence of the desired universal tables. The key observation is that discarding a single list $L_{v,i} \in \mathcal L_v$ eliminates all bad selections containing the table entry $(v,i)$. As we will see, the bound on the number of pairwise disjoint bad selections allows us to eliminate \emph{all} bad selections while discarding only a small fraction of the candidate lists from each table.

\begin{lemma}
    \label{lem:universal_tables}
    There exist tables $\mathcal L_v = \big(L_{v,i}\big)_{i \in [N^3]}$ for each identifier $v \in [N]$, where candidate list $L_{v,i}$ is a permutation of $[N]$. 
    For every graph $H$ with node identifiers in $[N]$, there exist index sets $I_v(H) \subseteq [N^3]$ defining subtables of permissible lists $\mathcal L_v(H) = \big(L_{v,i}\big)_{i \in I_v(H)}$ for each node $v \in V(H)$ such that the following holds.    
    \begin{itemize}
        \item $\mathcal L_v(H)$ contains at least $N^3-N^2+1$ permissible lists.
        \item If each node $v \in V(H)$ chooses \emph{any} permissible list from $\mathcal L_v(H)$ as its preference list, then there is no bad subset $C \subseteq V(H)$.
    \end{itemize}
\end{lemma}

\begin{proof}
    We sample the tables $\mathcal L_v$ independently and uniformly at random as before. By \Cref{lem:disjoint_bad_selections}, for any fixed graph $H$ with $V(H) \subseteq [N]$, the probability that there exist $N^2$ pairwise disjoint bad selections is less than $2^{-N^2}$.

    Observe that there are at most $2^N$ choices for the node set of $H$ and at most $2^{\binom{N}{2}}$ choices for its edge set. Hence, the total number of graphs $H$ with node identifiers in $[N]$ is at most $2^N \cdot 2^{\binom{N}{2}} \leq 2^{N^2}$.
    Taking a union bound over all such graphs, the probability that there exists a graph $H$ with $N^2$ pairwise disjoint bad selections is less than one. Consequently, there exist universal tables $\mathcal L_v$ such that no graph $H$ with node identifiers in $[N]$ admits $N^2$ pairwise disjoint bad selections.

    Fix such universal tables and consider an arbitrary graph $H$ with $V(H) \subseteq [N]$. Let $\mathcal W$ be a \emph{maximal} collection of pairwise disjoint bad selections for $H$. For each node $v \in V(H)$, we obtain the subtable $\mathcal L_v(H)$ of permissible lists by discarding all lists from $\mathcal L_v$ that occur in a bad selection in $\mathcal W$. More formally, we define
    \[
        I_v(H) = [N^3] \setminus
        \Big\{i \in [N^3] \mid (v,i) \in \bigcup_{W \in \mathcal W} W \Big\} \qquad \text{and} \qquad \mathcal L_v(H) = \big(L_{v,i}\big)_{i \in I_v(H)}~.
    \]

    Since $|\mathcal W| < N^2$ and each $W \in \mathcal W$ contains at most one list in $\mathcal L_v$, we have
    \[
        |\mathcal L_v(H)| \geq N^3 - |\mathcal W| \geq N^3-N^2+1~,
    \]
    establishing the first property.

    To establish the second property, suppose that each node $v \in V(H)$ chooses an arbitrary permissible list $L_{v,i_v}$ with $i_v \in I_v(H)$ as its preference list. Assume for the sake of contradiction that there exists a bad subset $C \subseteq V(H)$ with respect to this assignment of preference lists. Then, by definition, the set of table entries $W' = \{(v,i_v) \mid v \in C\}$
    is a bad selection for $H$. 
    
    Recall that we discarded all lists in $\mathcal L_v$ corresponding to table entries contained in any bad selection in $W \in \mathcal W$. Since $W'$ consists only of table entries from lists in $\mathcal L_v(H)$ from which we removed all lists with entries in bad selections from $\mathcal W$, it must be disjoint from every bad selection in $\mathcal W$. This contradicts the maximality of $\mathcal W$.
\end{proof}

So far, we have shown that for any graph $H$, we can obtain a large subtable of permissible lists $\mathcal L_v(H)$ from the universal table of candidate lists $\mathcal L_v$ for each node $v \in V(H)$. Importantly, if each node $v$ chooses an arbitrary permissible list from $\mathcal L_v(H)$ as its preference list in \Cref{alg:init}, then no subset $C \subseteq V(H)$ is bad.

\subsection{Deterministic Construction in the \local Model}

A naive approach to computing such an assignment of preference lists for $G$ would be to gather the entire graph and compute the permissible subtables $\mathcal L_v(G)$ by exhaustive search. However, gathering the entire graph may take considerably more than $O(\log n)$ rounds in the \local model.

Instead, we exploit the fact that the permissible subtables contain almost all candidate lists. The idea is that each node $u$ computes the permissible subtables $\mathcal L_v(B_{u,r})$ for all nodes $v$ in its local $r$-hop neighborhood $B_{u,r}$ and communicates the respective subtables to these nodes.

Since different neighborhoods may overlap, each node $v$ may receive several different subtables of permissible lists. However, since all these subtables originate from the same universal table $\mathcal L_v$ and each excludes only a small fraction of its entries, we can guarantee that their intersection is nonempty. Consequently, each node can choose a preference list that is permissible in every $r$-hop neighborhood containing it. We formalize this selection procedure in the following definition.

\begin{definition}[Preference list selection]              \label{def:final_preference_lists}
    Fix an integer $r \geq 1$ and universal tables $\mathcal L_v$ as in \Cref{lem:universal_tables}. For each node $u \in V$, let $B_{u,r} = G[N_r[u]]$ denote the subgraph induced by the radius-$r$ ball around $u$. For each such subgraph, fix subtables of permissible lists $\mathcal L_v(B_{u,r})$ for all $v \in N_r[u]$ satisfying the properties of \Cref{lem:universal_tables}.
    For each node $v \in V$, we define $I_v = \bigcap_{u \in N_r[v]} I_v(B_{u,r})$.
    
    We obtain the final preference list $L_v$ of $v$ by choosing an arbitrary index $i_v \in I_v$ and restricting the corresponding candidate list $L_{v,i_v}$ to the neighbors of $v$ in $G$.
\end{definition}

\begin{lemma}
    \label{lem:local_preference_lists}
    The preference lists $L_v$ obtained according to \Cref{def:final_preference_lists} are well-defined and no subset $C \subseteq V$ contained in a radius-$r$ ball of $G$ is bad.
\end{lemma}

\begin{proof}
    We first show that $I_v$ is nonempty for every node $v \in V$. By \Cref{lem:universal_tables}, each index set $I_v(B_{u,r})$ excludes at most $N^2-1$ indices from $[N^3]$. Since $|N_r[v]| \leq N$, we obtain
    \[
        |I_v| \geq N^3 - N(N^2-1) = N~.
    \]

    Now fix an arbitrary node $u \in V$. By construction, every node $v \in N_r[u]$ has chosen a candidate list that is permissible with respect to $B_{u,r}$.

    Observe that for any subset $C \subseteq N_r[u]$, restricting the preference lists $L_v$ to the neighbors of $v$ in $G[C]$ yields the same lists as restricting the corresponding permissible lists in $\mathcal L_v(B_{u,r})$ to these neighbors. Consequently, by \Cref{lem:universal_tables}, no subset $C \subseteq N_r[u]$ is bad.
\end{proof}

Let $L_v$ be the preference lists according to \Cref{def:final_preference_lists}. Our goal is to bound the number of underproposing nodes when executing the proposal procedure on $G[C]$ for an arbitrary subset $C \subseteq V$. To this end, fix a target set $B \subseteq C$ and an acyclic orientation of $G[C]$, and let $X$ denote the set of nodes that underpropose to $B$ when running the proposal algorithm on $G[C]$ with lists $L_v$.

A natural approach would be to partition $C$ into sets $S$, each contained in an $r$-hop neighborhood, and bound the number of underproposing nodes in each part separately. By \Cref{lem:local_preference_lists}, we know that at most $|S|/16$ nodes underpropose to $B \cap S$ when executing the proposal procedure on $G[S]$. However, when executing the proposal procedure on $G[C]$, nodes in $S$ may have additional outgoing neighbors in $C \setminus S$ and consequently make different proposals.

To address this issue, consider a ball around some $u \in X$ and let $S = C \cap N_{i+1}[u]$ for some $i < r$. Observe that nodes in $C \cap N_i[u]$ have the same neighbors from $C$ when we restrict the proposal procedure to $G[S]$. Consequently, we can still use \Cref{lem:local_preference_lists} to bound $|X \cap N_i[u]|$ by $|S|/16$.
The crucial idea is now to use a ball-growing argument to choose $i$ such that $|X \cap N_{i+2}[u]| \leq 2|X \cap N_i[u]|$. This allows us to account for all underproposing nodes in $S$ and in the first layer immediately outside $S$, at the cost of increasing our bound from $|S|/16$ to $|S|/8$.

\begin{lemma}   
    \label{lem:global_underproposing}
    Suppose that the preference lists $L_v$ are chosen according to \Cref{def:final_preference_lists} with the value $r = 2\lceil\log_2 N\rceil$. Then, for any $B \subseteq C \subseteq V$ and any acyclic orientation of $G[C]$, at most $|C|/8$ nodes in $C$ underpropose to $B$.
\end{lemma}

\begin{proof}
    We prove the statement by induction on $|C|$. Fix an arbitrary acyclic orientation of $G[C]$ and let $X \subseteq C$ denote the set of nodes that underpropose to $B$. If $X = \emptyset$, the statement holds trivially.
    The idea is to identify a nonempty subset $S \subseteq C$ such that we can account for all nodes in $X$ that belong to $S$ or have a neighbor in $S$ by showing that their number is at most $|S|/8$. We can then remove $S$ from $C$ and apply the induction hypothesis to $C \setminus S$ to bound the number of remaining underproposing nodes by $|C \setminus S|/8$.

    To identify such a subset $S$, we fix an arbitrary node $u \in X$ and grow a ball around $u$ in the original graph $G$, increasing its radius by two in each step.
    We claim that there exists an even integer $0 \leq i < r$ such that $|X \cap N_{i+2}[u]| \leq 2|X \cap N_i[u]|$. Otherwise, since $u \in X$, the number of nodes of $X$ contained in the ball would more than double in each step, implying that $|X \cap N_r[u]| > 2^{r/2} \geq N$, a contradiction.

    Let $S = C \cap N_{i+1}[u]$. We consider the proposal procedure on the two subgraphs induced by $S$ and $C \setminus S$, respectively, inheriting the orientation of $G[C]$ and restricting $B$ to the respective node sets.
    Since $S$ is contained in an $r$-hop neighborhood, we know by \Cref{lem:local_preference_lists} that $S$ is not bad. In particular, at most $|S|/16$ nodes underpropose to $B \cap S$ when executing the proposal procedure on $G[S]$. We would like to apply this upper bound to $|X \cap N_i[u]|$. Recall, however, that $X$ denotes the set of nodes that underpropose to $B$ when executing the proposal procedure on $G[C]$.

    The key observation is that for every node $v \in C \cap N_i[u]$, underproposing is equivalent in both executions. More precisely, since all neighbors of $v$ in $G[C]$ belong to $S$, both its outgoing neighborhood and its proposals remain unchanged when restricting the proposal procedure to $G[S]$.
    Consequently, every node in $X \cap N_i[u]$ also underproposes to $B \cap S$ when executing the proposal procedure on $G[S]$. Combining the above upper bound with our choice of $i$, we obtain
    \[
        |X \cap N_{i+2}[u]|
        \leq 2|X \cap N_i[u]|
        \leq 2 \cdot \frac{|S|}{16}
        = \frac{|S|}{8}~.
    \]

    Similarly, every node in $C \setminus N_{i+2}[u]$ has no neighbor in $S$. Hence, for these nodes, underproposing is equivalent when executing the proposal procedure on $G[C]$ and on $G[C \setminus S]$, respectively. Consequently, every node in $X \setminus N_{i+2}[u]$ also underproposes to $B \setminus S$ when executing the proposal procedure on $G[C \setminus S]$. Since $u \in S$, we can apply the induction hypothesis to the strictly smaller set $C \setminus S$ and obtain
    \[
        |X \setminus N_{i+2}[u]| \leq \frac{|C \setminus S|}{8}~.
    \]

    Combining both bounds, we obtain
    \[
        |X| = |X \cap N_{i+2}[u]| + |X \setminus N_{i+2}[u]|
        \leq \frac{|S|}{8} + \frac{|C \setminus S|}{8}
        = \frac{|C|}{8}~. \qedhere
    \]
\end{proof}

We are now ready to prove \Cref{claim:anyB}. We first show that the preference lists from \Cref{def:final_preference_lists} can be computed deterministically in $O(\log n)$ rounds in the \local model.

It then remains to translate the bound on the number of underproposing nodes from \Cref{lem:global_underproposing} into a bound on their degree sum. The difficulty is that even a small fraction of the nodes may account for a large fraction of the total degree. To address this issue, consider an arbitrary degree threshold $k \geq 1$ and suppose we remove all nodes of degree less than $k$, retaining the orientation of the remaining edges. Since edges are oriented towards nodes of equal or higher degree, every outgoing neighbor of a node of degree at least $k$ must itself have degree at least $k$. Consequently, removing these nodes does not affect the outgoing proposals of the remaining nodes.

This allows us to apply \Cref{lem:global_underproposing} separately to the set of nodes of degree at least $k$ for every degree threshold $k$. By subsequently summing over all thresholds, we count each underproposing node as often as its degree.

\begin{proof}[Proof of \Cref{claim:anyB}]
    Let $r = 2\lceil\log_2 N\rceil$. We first show how to compute the preference lists from \Cref{def:final_preference_lists} deterministically in $O(\log n)$ rounds in the \local model.
    Recall that the universal tables $\mathcal L_v$ from \Cref{lem:universal_tables} depend only on $N$. Hence, each node can independently compute the same collection of universal tables by exhaustive search. More precisely, each node enumerates all possible collections of tables in lexicographic order and selects the first collection satisfying the properties of \Cref{lem:universal_tables} for every graph $H$ with $V(H) \subseteq [N]$. While this requires substantial local computation, it does not require any communication.

    Next, each node $u$ collects its $r$-hop neighborhood $B_{u,r}$ and computes the subtables of permissible lists $\mathcal L_v(B_{u,r})$ for all $v \in N_r[u]$, again by exhaustive search. Node $u$ then communicates the corresponding index sets $I_v(B_{u,r})$ to the respective nodes $v$. Consequently, each node $v$ can locally compute the intersection $I_v = \bigcap_{u \in N_r[v]} I_v(B_{u,r})$, which is nonempty by \Cref{lem:local_preference_lists}. Each node $v$ selects the smallest index $i_v \in I_v$ and obtains its preference list $L_v$ by restricting $L_{v,i_v}$ to its neighbors in $G$.
    Since collecting the $r$-hop neighborhoods and communicating the index sets each require only $O(r)$ rounds in the \local model, the preference lists can be computed in $O(\log n)$ rounds.

    Second, we show that the preference lists computed above satisfy the desired degree-sum bound simultaneously for all $B \subseteq C \subseteq V$.
    Fix arbitrary sets $B \subseteq C \subseteq V$ and consider the proposal procedure on $G[C]$. Let $d_v$ denote the degree of $v$ in $G[C]$. We orient the edges according to these degrees and restrict each preference list $L_v$ to the outgoing neighbors of $v$ in $G[C]$. Let $A \subseteq C$ denote the set of nodes that underpropose to $B$.

    The key observation is that, since edges are oriented towards nodes of equal or higher degree, we can restrict the graph to nodes of degree at least $k$ without affecting their outgoing proposals. More formally, for every integer $k \geq 1$, let $U_k = \{v \in C \mid d_v \geq k\}$.

    Consider the proposal procedure on $G[U_k]$, inheriting the edge orientation from $G[C]$. Since every outgoing neighbor of a node $v \in U_k$ has degree at least $d_v \geq k$, all its outgoing neighbors belong to $U_k$. Consequently, its outgoing proposals remain unchanged when restricting the proposal procedure to $G[U_k]$.

    In particular, every node in $A \cap U_k$ still underproposes to $B \cap U_k$. Since the inherited orientation is acyclic, we can apply \Cref{lem:global_underproposing} to obtain $|A \cap U_k| \leq \frac{|U_k|}{8}$.
    Summing over all degree thresholds and observing that each node $v \in C$ belongs to exactly $d_v$ sets $U_k$, we obtain
    \[
        \sum_{v \in A} d_v
        = \sum_{k \geq 1} |A \cap U_k|
        \leq \frac{1}{8} \sum_{k \geq 1} |U_k|
        = \frac{1}{8} \sum_{v \in C} d_v
        = \frac{|E(G[C])|}{4}~. \qedhere
    \]
\end{proof}

\section*{Acknowledgements}
Funded by the European Union. Views and opinions expressed are, however, those of the author(s) only
and do not necessarily reflect those of the European Union or the European Research Council. Neither the
European Union nor the granting authority can be held responsible for them. This work is supported by ERC
grant OLA-TOPSENS (grant agreement number 101162747) under the Horizon Europe funding programme.
This work is also supported by the Ulla Tuominen Foundation.

\section*{AI Methodology}
The result was obtained by GPT-6.3 Astra. This manuscript, however, was written for a human-centered exposition, by the authors themselves, who take full responsibility for its content and correctness.

\clearpage
\bibliographystyle{alphaurl}
\bibliography{ref-det-mm}

@inproceedings{awerbuch-goldberg-etal-1989-network-decomposition-and,
  author = {Baruch Awerbuch and Andrew V. Goldberg and Michael Luby and Serge A. Plotkin},
  title = {Network Decomposition and Locality in Distributed Computation},
  booktitle = {30th Annual Symposium on Foundations of Computer Science, Research Triangle Park, North Carolina, USA, 30 October - 1 November 1989},
  pages = {364--369},
  year = {1989},
  publisher = {IEEE Computer Society},
  doi = {10.1109/SFCS.1989.63504}
}

@misc{balliu-brandt-etal-2026-lower-bound,
  author = {Alkida Balliu and Sebastian Brandt and Francesco d'Amore and Kritika Kashyap and Fabian Kuhn and Yannic Maus and Dennis Olivetti and Gustav Schmid and Jukka Suomela},
  title = {A Lower Bound for Distributed Vertex Coloring},
  year = {2026},
  eprinttype = {arXiv},
  eprint = {2612.21181}
}

@inproceedings{balliu-brandt-etal-2019-lower-bounds-for-maximal,
  author = {Alkida Balliu and Sebastian Brandt and Juho Hirvonen and Dennis Olivetti and Mika{\"e}l Rabie and Jukka Suomela},
  editor = {David Zuckerman},
  title = {Lower Bounds for Maximal Matchings and Maximal Independent Sets},
  booktitle = {60th IEEE Annual Symposium on Foundations of Computer Science, FOCS 2019, Baltimore, Maryland, USA, November 9-12, 2019},
  pages = {481--497},
  year = {2019},
  publisher = {IEEE Computer Society},
  doi = {10.1109/FOCS.2019.00037}
}

@article{balliu-brandt-etal-2021-lower-bounds-for-maximal,
  author = {Alkida Balliu and Sebastian Brandt and Juho Hirvonen and Dennis Olivetti and Mika{\"e}l Rabie and Jukka Suomela},
  title = {Lower Bounds for Maximal Matchings and Maximal Independent Sets},
  journal = {Journal of the ACM},
  volume = {68},
  number = {5},
  pages = {39:1--39:30},
  year = {2021},
  doi = {10.1145/3461458}
}

@article{barenboim-elkin-etal-2016-the-locality-of-distributed,
  author = {Leonid Barenboim and Michael Elkin and Seth Pettie and Johannes Schneider},
  title = {The Locality of Distributed Symmetry Breaking},
  journal = {Journal of the ACM},
  volume = {63},
  number = {3},
  pages = {20:1--20:45},
  year = {2016},
  doi = {10.1145/2903137}
}

@article{cole-vishkin-1986-deterministic-coin-tossing-with,
  author = {Richard Cole and Uzi Vishkin},
  title = {Deterministic Coin Tossing with Applications to Optimal Parallel List Ranking},
  journal = {Information and Control},
  volume = {70},
  number = {1},
  pages = {32--53},
  year = {1986},
  doi = {10.1016/S0019-9958(86)80023-7}
}

@misc{daviespeck2026robustshatteringarguments,
	title={Robust Shattering Arguments},
	author={Peter Davies-Peck and Mohsen Ghaffari and Magnús M. Halldórsson and Yannic Maus and Alexandre Nolin},
	year={2026},
	eprint={2606.27847},
	archivePrefix={arXiv},
	primaryClass={cs.DS},
}

@inproceedings{faour-ghaffari-etal-2023-local-distributed-rounding,
  author = {Salwa Faour and Mohsen Ghaffari and Christoph Grunau and Fabian Kuhn and V{\'a}clav Rozho{\v{n}}},
  editor = {Nikhil Bansal and Viswanath Nagarajan},
  title = {Local Distributed Rounding: Generalized to {MIS}, Matching, Set Cover, and Beyond},
  booktitle = {Proceedings of the 2023 ACM-SIAM Symposium on Discrete Algorithms, SODA 2023, Florence, Italy, January 22-25, 2023},
  pages = {4409--4447},
  year = {2023},
  publisher = {SIAM},
  doi = {10.1137/1.9781611977554.ch168}
}

@inproceedings{fischer-ghaffari-kuhn-2017-deterministic-distributed,
  author = {Manuela Fischer and Mohsen Ghaffari and Fabian Kuhn},
  editor = {Chris Umans},
  title = {Deterministic Distributed Edge-Coloring via Hypergraph Maximal Matching},
  booktitle = {58th IEEE Annual Symposium on Foundations of Computer Science, FOCS 2017, Berkeley, CA, USA, October 15-17, 2017},
  pages = {180--191},
  year = {2017},
  publisher = {IEEE Computer Society},
  doi = {10.1109/FOCS.2017.25}
}

@inproceedings{fischer-2017-improved-deterministic-distributed,
  author = {Manuela Fischer},
  editor = {Andr{\'e}a W. Richa},
  title = {Improved Deterministic Distributed Matching via Rounding},
  booktitle = {31st International Symposium on Distributed Computing, DISC 2017, Vienna, Austria, October 16-20, 2017},
  series = {LIPIcs},
  volume = {91},
  pages = {17:1--17:15},
  year = {2017},
  publisher = {Schloss Dagstuhl - Leibniz-Zentrum f{\"u}r Informatik},
  doi = {10.4230/LIPIcs.DISC.2017.17}
}

@inproceedings{ghaffari-grunau-2023-faster-deterministic-distributed,
  author = {Mohsen Ghaffari and Christoph Grunau},
  editor = {Barna Saha and Rocco A. Servedio},
  title = {Faster Deterministic Distributed {MIS} and Approximate Matching},
  booktitle = {Proceedings of the 55th Annual ACM Symposium on Theory of Computing, STOC 2023, Orlando, FL, USA, June 20-23, 2023},
  pages = {1777--1790},
  year = {2023},
  publisher = {ACM},
  doi = {10.1145/3564246.3585243}
}

@inproceedings{ghaffari-grunau-2024-near-optimal-deterministic-network,
  author = {Mohsen Ghaffari and Christoph Grunau},
  title = {Near-Optimal Deterministic Network Decomposition and Ruling Set, and Improved {MIS}},
  booktitle = {65th IEEE Annual Symposium on Foundations of Computer Science, FOCS 2024, Chicago, IL, USA, October 27-30, 2024},
  pages = {2148--2179},
  year = {2024},
  publisher = {IEEE},
  doi = {10.1109/FOCS61266.2024.00007}
}

@misc{ghaffari-grunau-2026-faster-deterministic-distributed-matching,
  author = {Mohsen Ghaffari and Christoph Grunau},
  title = {Faster Deterministic Distributed Matching: Breaking the Log-Squared Barrier},
  year = {2026},
  eprinttype = {arXiv},
  eprint = {2612.31570}
}

@inproceedings{ghaffari-grunau-etal-2023-improved-distributed-network,
  author = {Mohsen Ghaffari and Christoph Grunau and Bernhard Haeupler and Saeed Ilchi and V{\'a}clav Rozho{\v{n}}},
  editor = {Nikhil Bansal and Viswanath Nagarajan},
  title = {Improved Distributed Network Decomposition, Hitting Sets, and Spanners, via Derandomization},
  booktitle = {Proceedings of the 2023 ACM-SIAM Symposium on Discrete Algorithms, SODA 2023, Florence, Italy, January 22-25, 2023},
  pages = {2532--2566},
  year = {2023},
  publisher = {SIAM},
  doi = {10.1137/1.9781611977554.ch97}
}

@inproceedings{ghaffari-grunau-rozhon-2021-improved-deterministic,
  author = {Mohsen Ghaffari and Christoph Grunau and V{\'a}clav Rozho{\v{n}}},
  editor = {D{\'a}niel Marx},
  title = {Improved Deterministic Network Decomposition},
  booktitle = {Proceedings of the 2021 ACM-SIAM Symposium on Discrete Algorithms, SODA 2021, Virtual Conference, January 10 - 13, 2021},
  pages = {2904--2923},
  year = {2021},
  publisher = {SIAM},
  doi = {10.1137/1.9781611976465.173}
}

@inproceedings{ghaffari-kuhn-2021-deterministic-distributed-vertex,
  author = {Mohsen Ghaffari and Fabian Kuhn},
  title = {Deterministic Distributed Vertex Coloring: Simpler, Faster, and without Network Decomposition},
  booktitle = {62nd IEEE Annual Symposium on Foundations of Computer Science, FOCS 2021, Denver, CO, USA, February 7-10, 2022},
  pages = {1009--1020},
  year = {2021},
  publisher = {IEEE},
  doi = {10.1109/FOCS52979.2021.00101}
}

@inproceedings{hanckowiak-karonski-panconesi-1998-on-the-distributed,
  _nodoi = {true},
  author = {Micha{\l} Ha{\'n}{\'c}kowiak and Micha{\l} Karo{\'n}ski and Alessandro Panconesi},
  booktitle = {Proceedings of the 9th Annual ACM-SIAM Symposium on Discrete Algorithms (SODA 1998)},
  pages = {219--225},
  publisher = {ACM/SIAM},
  title = {On the Distributed Complexity of Computing Maximal Matchings},
  year = {1998},
  url = {https://dblp.org/rec/conf/soda/HanckowiakKP98}
}

@inproceedings{hanckowiak-karonski-panconesi-1999-a-faster-distributed,
  author = {Micha{\l} Ha{\'n}{\'c}kowiak and Micha{\l} Karo{\'n}ski and Alessandro Panconesi},
  title = {A Faster Distributed Algorithm for Computing Maximal Matchings Deterministically},
  booktitle = {Proceedings of the 18th Annual ACM Symposium on Principles of Distributed Computing, PODC 1999, Atlanta, GA, USA},
  pages = {219--228},
  year = {1999},
  publisher = {ACM},
  doi = {10.1145/301308.301360}
}

@article{israeli-itai-1986-a-fast-and-simple-randomized-parallel,
  author = {Amos Israeli and Alon Itai},
  title = {A Fast and Simple Randomized Parallel Algorithm for Maximal Matching},
  journal = {Information Processing Letters},
  volume = {22},
  number = {2},
  pages = {77--80},
  year = {1986},
  doi = {10.1016/0020-0190(86)90144-4}
}

@inproceedings{kuhn-moscibroda-wattenhofer-2004-what-cannot-be,
  author = {Fabian Kuhn and Thomas Moscibroda and Roger Wattenhofer},
  editor = {Soma Chaudhuri and Shay Kutten},
  title = {What cannot be computed locally!},
  booktitle = {Proceedings of the Twenty-Third Annual ACM Symposium on Principles of Distributed Computing, PODC 2004, St. John's, Newfoundland, Canada, July 25-28, 2004},
  pages = {300--309},
  year = {2004},
  publisher = {ACM},
  doi = {10.1145/1011767.1011811}
}

@article{kuhn-moscibroda-wattenhofer-2016-local-computation,
  author = {Fabian Kuhn and Thomas Moscibroda and Roger Wattenhofer},
  title = {Local Computation: Lower and Upper Bounds},
  journal = {Journal of the ACM},
  volume = {63},
  number = {2},
  pages = {17:1--17:44},
  year = {2016},
  doi = {10.1145/2742012}
}

@inproceedings{linial-1987-distributive-graph-algorithms-global,
  author = {Nathan Linial},
  title = {Distributive Graph Algorithms-Global Solutions from Local Data},
  booktitle = {28th Annual Symposium on Foundations of Computer Science, Los Angeles, California, USA, 27-29 October 1987},
  pages = {331--335},
  year = {1987},
  publisher = {IEEE Computer Society},
  doi = {10.1109/SFCS.1987.20}
}

@article{linial-1992-locality-in-distributed-graph-algorithms,
  author = {Nathan Linial},
  title = {Locality in Distributed Graph Algorithms},
  journal = {SIAM Journal on Computing},
  volume = {21},
  number = {1},
  pages = {193--201},
  year = {1992},
  doi = {10.1137/0221015}
}

@inproceedings{panconesi-srinivasan-1992-improved-distributed,
  author = {Alessandro Panconesi and Aravind Srinivasan},
  editor = {S. Rao Kosaraju and Mike Fellows and Avi Wigderson and John A. Ellis},
  title = {Improved Distributed Algorithms for Coloring and Network Decomposition Problems},
  booktitle = {Proceedings of the 24th Annual ACM Symposium on Theory of Computing, May 4-6, 1992, Victoria, British Columbia, Canada},
  pages = {581--592},
  year = {1992},
  publisher = {ACM},
  doi = {10.1145/129712.129769}
}

@inproceedings{rozhon-ghaffari-2020-polylogarithmic-time-deterministic,
  author = {V{\'a}clav Rozho{\v{n}} and Mohsen Ghaffari},
  editor = {Konstantin Makarychev and Yury Makarychev and Madhur Tulsiani and Gautam Kamath and Julia Chuzhoy},
  title = {Polylogarithmic-time deterministic network decomposition and distributed derandomization},
  booktitle = {Proceedings of the 52nd Annual ACM SIGACT Symposium on Theory of Computing, STOC 2020, Chicago, IL, USA, June 22-26, 2020},
  pages = {350--363},
  year = {2020},
  publisher = {ACM},
  doi = {10.1145/3357713.3384298}
}
\end{document}